\documentclass
	[
		10 pt
	]
	{article}

\usepackage
	[
		a4paper,
		left = 2.500 cm,
		right = 2.500 cm,
		top = 2.500 cm,
		bottom = 3.000 cm
	]
	{geometry}
\usepackage{import}
\usepackage{tikz, pgf, pgfplots}
\usetikzlibrary
	{
		3d,
		angles,
		arrows,											
		arrows.meta,
		automata,										
		backgrounds,
		bending,
		calc,
		chains,
		datavisualization.formats.functions,			
		decorations.pathmorphing,
		decorations.pathreplacing,
		decorations.text,
		fadings,
		fit,
		graphs,
		graphs.standard,
		matrix,
		patterns,
		positioning,									
		quantikz2,
		quotes,
		shadings,
		shadows,
		shadows.blur,
		shapes,
		shapes.geometric,
		trees
	}
\tikzset{
	every state/.style = {
		circle, draw, semithick,
		minimum size = 10.000 mm,			
		fill = WordAquaAccent2Lighter40,
	},
	initial text = {},
	every initial by arrow/.style = ->,
	double distance = 2.000 pt,
	every edge/.style = {
		->, draw,
		> = { Latex [round] },
		shorten >= 1.000 pt,
		auto,
		semithick
	}
}
\pgfplotsset{compat = newest}
\usepgflibrary
	{
		shapes.misc
	}
\usepgfplotslibrary
	{
		dateplot
	}
\usepackage{tikzpeople}
\usepackage{fontawesome6}
\usepackage{smartdiagram}

\usepackage{amsmath}
\usepackage{amssymb}
\usepackage{amsthm}
\allowdisplaybreaks
\usepackage{refcount}
\usepackage{calc}
\usepackage[bb = boondox]{mathalfa}
\usepackage{dsfont}
\usepackage{newtxmath}
\usepackage{mathtools}
\usepackage{multicol}
\usepackage{physics2}
\usephysicsmodule{ab.legacy}
\usephysicsmodule{braket}
\usephysicsmodule{diagmat}
\usephysicsmodule{nabla.legacy}
\usepackage{empheq}
\usepackage[ compat = newest ]{yquant}

\usepackage{sectsty}
\allsectionsfont{\color{WordBlue}}
\usepackage[x11names]{xcolor}
\usepackage{varwidth}
\usepackage{graphicx}
\usepackage{wrapfig}
\usepackage{subcaption}
\usepackage{xurl}                                                                                  %
\usepackage{hyperref}
\hypersetup
	{
		colorlinks,
		linkcolor = {RedPurple},
		citecolor = {WordBlueDarker25},
		urlcolor = {WordAquaDarker50}
	}
\usepackage{tabularray}
\UseTblrLibrary{ amsmath }
\usepackage{booktabs}
\usepackage{colortbl}
\usepackage{float}
\usepackage{nicematrix}
\usepackage{cellspace}
\usepackage{makecell}
\usepackage{multirow}
\usepackage{caption}
\usepackage[ linesnumbered, tworuled, vlined ] {algorithm2e}
\usepackage{appendix}
\usepackage{enumitem}
\usepackage{siunitx}
\usepackage{xintexpr}
\usepackage{spreadtab}
\usepackage{framed}
\usepackage{svg}
\usepackage{lipsum}
\usepackage{listings}
\definecolor{DarkIndianRed}{HTML}{8C3232}
\definecolor{MyLightRed}{RGB}{244, 213, 245}
\definecolor{Purple}{HTML}{911146}
\definecolor{PurpleDark}{RGB}{102, 0, 102}
\definecolor{PurpleDS}{HTML}{9650C8}
\definecolor{RedDarkLight}{HTML}{EA005F}
\definecolor{RedDarkLightest}{HTML}{FF0088}
\definecolor{RedPurple}{HTML}{AA007F}
\definecolor{RedPurpleDS}{HTML}{C83278}
\definecolor{WordPinkAccent1Darker25}{HTML}{B3186D}
\definecolor{WordPinkAccent1Darker50}{HTML}{781049}
\definecolor{WordPinkAccent1Lighter40}{HTML}{EE80BC}
\definecolor{WordPinkAccent1Lighter60}{HTML}{F3AAD2}
\definecolor{WordPinkAccent1Lighter80}{HTML}{F9D4E8}
\definecolor{WordRed}{RGB}{255, 0, 102}
\definecolor{WordRedAccent5Lighter60}{HTML}{F5B5A7}
\definecolor{WordRedAccent5Darker25}{HTML}{B23214}
\definecolor{MagentaDark}{RGB}{106, 65, 152}
\definecolor{MagentaDS}{HTML}{C85096}
\definecolor{MagentaLight}{RGB}{128, 100, 162}
\definecolor{MagentaLighter}{RGB}{161, 106, 221}
\definecolor{MagentaVeryDark}{RGB}{97, 75, 128}
\definecolor{MagentaVeryLight}{RGB}{178, 162, 201}
\definecolor{OrangeDS}{HTML}{E67832}
\definecolor{WordOrangeAccent2Lighter60}{HTML}{FCD3A4}
\definecolor{WordOrangeAccent4Lighter60}{HTML}{F7C5A1}
\definecolor{GreenDark}{HTML}{225522}
\definecolor{GreenDS}{HTML}{82C896}
\definecolor{GreenLighter1}{HTML}{00B383}
\definecolor{GreenLighter2}{HTML}{00AA7F}
\definecolor{GreenLightest}{HTML}{00FFA0}
\definecolor{GreenTeal}{HTML}{008080}
\definecolor{WordLightGreen}{RGB}{140, 214, 192}
\definecolor{WordGreen}{RGB}{0, 176, 80}
\definecolor{BlueDS}{HTML}{3278C8}
\definecolor{BlueVeryDark}{HTML}{222255}
\definecolor{MyBlue}{RGB}{0, 64, 128}
\definecolor{MyDarkBlue}{RGB}{0, 51, 102}
\definecolor{MyVeryLightBlue}{RGB}{211, 245, 247}
\definecolor{WordBlue}{RGB}{19, 65, 99}
\definecolor{WordBlueDark}{RGB}{46, 116, 181}
\definecolor{WordBlueDarker}{RGB}{31, 78, 121}
\definecolor{WordBlueDarker25}{RGB}{54, 96, 146}
\definecolor{WordBlueDarker50}{RGB}{36, 64, 98}
\definecolor{WordBlueDarkest}{RGB}{0, 32, 96}
\definecolor{WordBlueLight}{RGB}{0, 112, 192}
\definecolor{WordBlueVeryLight}{HTML}{00B0F0}
\definecolor{WordIceBlue}{RGB}{223, 227, 229}
\definecolor{WordAquaAccent1Darker25}{HTML}{276E8B}
\definecolor{WordAquaAccent1Darker50}{HTML}{1A495D}
\definecolor{WordAquaAccent1Lighter40}{HTML}{7FC0DB}
\definecolor{WordAquaAccent1Lighter60}{HTML}{A9D5E7}
\definecolor{WordAquaAccent1Lighter80}{HTML}{D4EAF3}
\definecolor{WordAquaAccent2Darker25}{HTML}{398E98}
\definecolor{WordAquaAccent2Darker50}{HTML}{265F65}
\definecolor{WordAquaAccent2Lighter40}{HTML}{9AD3D9}
\definecolor{WordAquaAccent2Lighter60}{HTML}{BCE1E5}
\definecolor{WordAquaAccent2Lighter80}{HTML}{DDF0F2}
\definecolor{WordAquaDarker25}{HTML}{31869B}
\definecolor{WordAquaDarker50}{HTML}{215967}
\definecolor{WordAquaLighter40}{HTML}{92CDDC}
\definecolor{WordAquaLighter60}{HTML}{B7DEE8}
\definecolor{WordAquaLighter80}{HTML}{DAEEF3}
\definecolor{CyanDS}{HTML}{50B4D2}
\definecolor{WordDarkerTeal}{RGB}{48, 82, 80}
\definecolor{WordDarkTeal}{RGB}{72, 123, 119}
\definecolor{WordDarkTealLighter80}{RGB}{207, 223, 234}
\definecolor{WordLightTeal}{RGB}{160, 199, 197}
\definecolor{WordVeryLightTeal}{RGB}{223, 236, 235}
\definecolor{WordTurquoiseLighter80}{RGB}{209, 238, 249}
\definecolor{Brown}{HTML}{666633}
\definecolor{WordGoldAccent1Darker25}{HTML}{C49A00}
\definecolor{WordGoldAccent1Lighter40}{HTML}{FFDF6A}
\definecolor{YellowDS}{HTML}{F0D228}
\definecolor{LavenderBlush}{RGB}{255, 240, 245}
\definecolor{MediumTurquoise}{RGB}{72, 209, 204}
\definecolor{PowderBlue}{RGB}{176, 224, 230}
\definecolor{SkyBlue}{RGB}{135, 206, 235}
\definecolor{Azure2}{RGB}{224, 238, 238}
\definecolor{Azure3}{RGB}{193, 205, 205}
\definecolor{CadetBlue4}{RGB}{83, 134, 139}
\definecolor{DarkSeaGreen1}{RGB}{193, 255, 193}
\definecolor{DeepPink4}{RGB}{139, 10, 80}
\definecolor{Honeydew2}{RGB}{224, 238, 224}
\definecolor{LightSkyBlue1}{RGB}{176, 226, 255}
\definecolor{LightSkyBlue3}{RGB}{141, 182, 205}
\definecolor{LightSkyBlue4}{RGB}{96, 123, 139}
\definecolor{LightSteelBlue1}{RGB}{202, 225, 255}
\definecolor{LightSteelBlue4}{RGB}{110, 123, 139}
\definecolor{MediumPurple1}{RGB}{171, 130, 255}
\definecolor{PaleTurquoise3}{RGB}{150, 205, 205}
\definecolor{PaleVioletRed3}{RGB}{205, 104, 137}
\definecolor{Purple1}{RGB}{155, 48, 255}
\definecolor{SeaGreen1}{RGB}{84, 255, 159}
\definecolor{SeaGreen2}{RGB}{78, 238, 148}
\definecolor{SeaGreen3}{RGB}{67, 205, 128}
\definecolor{SkyBlue1}{HTML}{87CEFF}
\definecolor{SkyBlue4}{RGB}{74, 112, 139}
\definecolor{SteelBlue1}{RGB}{99, 184, 255}
\definecolor{Thistle3}{RGB}{205, 181, 205}
\definecolor{Turquoise4}{RGB}{0, 134, 139}
\definecolor{VioletRed1}{RGB}{255, 62, 150}
\definecolor{VioletRed2}{RGB}{208, 32, 144}
\definecolor{VioletRed3}{RGB}{199, 21, 133}
\definecolor{VioletRed4}{RGB}{139, 10, 80}
\usepackage{etoolbox}
\usepackage
	[
		most
	]
	{tcolorbox}
\tcbset
{
	cb title/.style = { title = { #1 } },
	cb left/.style = { grow to left by = #1 },
	cb right/.style = { grow to right by = #1 },
	MyColoredBox/.style =
	{
		breakable,
		enhanced,
		grow to left by = 0.000 cm,			
		grow to right by = 0.000 cm,		
		enhanced jigsaw,
		skin = enhanced,
		center title,
		fonttitle = \bfseries,
		varwidth boxed title,
		colback = white,											
		colframe = white,											
		arc = 3.000 mm,
		boxrule = 0.000 pt,
	},
}
\tcbset{
	MyInfoPanel/.style = {
		enhanced, sharp corners,
		colback = Seashell1!50,
		boxrule = 0.400 mm,
		frame hidden,
		overlay = {
			\draw [ Seashell3, line width = 0.400 mm ]
			([ xshift = - 10.000 mm ]frame.north east)
			-- (frame.north east)
			-- ([ yshift = - 10.000 mm ]frame.north east);
			\draw [ Seashell3, line width = 0.400 mm ]
			([ xshift = 10.000 mm ]frame.south west)
			-- (frame.south west)
			-- ([ yshift = 10.000 mm ]frame.south west);
		},
		left = 1.000 mm, right = 1.000 mm, top = 1.000 mm, bottom = 1.000 mm,
		width=\linewidth
	}
}
\tcbset{
	MyFigurePanel/.style = {
		enhanced, sharp corners,
		colback = WordIceBlue!25,
		boxrule = 0.400 mm,
		frame hidden,
		overlay = {
			\draw [ WordIceBlue, line width = 0.400 mm ]
			([ xshift = 10.000 mm ]frame.north west)
			-- (frame.north west)
			-- ([ yshift = - 10.000 mm ]frame.north west);
			\draw [ WordIceBlue, line width = 0.400 mm ]
			([ xshift = - 10.000 mm ]frame.south east)
			-- (frame.south east)
			-- ([ yshift = 10.000 mm ]frame.south east);
		},
		left = 1.000 mm, right = 1.000 mm, top = 1.000 mm, bottom = 1.000 mm,
		width=\linewidth
	}
}
\tcbset{
	MyInfoBoxStyle/.style = {
		breakable, enhanced jigsaw,
		colbacktitle = CyanDS,
		coltitle = black,
		colback = WordAquaAccent1Lighter80!40,
		colframe = white,
		arc = 1.750 mm,
		boxrule = 0.000 pt,
		center title, fonttitle = \bfseries,
		varwidth boxed title
	}
}
\newtcolorbox { MyColoredEnvironment } [ 1 ] [ ] { MyColoredBox, #1 }
\newtcolorbox{MyInfoBox}[1][Synopsis]{MyInfoBoxStyle, title = {#1}}
\newcounter{MyConclusion}[section]
\renewcommand{\theMyConclusion}{\thesection.\arabic{MyConclusion}}
\newtcolorbox{MyConclusion} [ 1 ] [ ]
	{
		breakable,
		enhanced,
		enhanced jigsaw,
		skin = enhanced,
		attach boxed title to top left = { xshift = -5.000 mm, yshift = 0.000 mm },
		boxed title style = { boxrule = 0.000 pt, sharp corners = all },
		colbacktitle = PaleVioletRed3!50,
		coltitle = black,
		fonttitle = \bfseries,
		varwidth boxed title,
		colback = WordPinkAccent1Lighter80!12,
		colframe = WordPinkAccent1Darker50,
		sharp corners = all,
		toprule = 0.000 mm,
		bottomrule = 0.500 mm,
		leftrule = 0.500 mm,
		rightrule = 0.000 mm,
		code = { \refstepcounter{MyConclusion} },
		title = {Συμπέρασμα~\the\theMyConclusion:\if\relax\detokenize{#1}\relax\else~#1\fi},
	}
\newtcolorbox{MyConclusion*} [ 1 ] [ ]
	{
		breakable,
		enhanced,
		enhanced jigsaw,
		skin = enhanced,
		attach boxed title to top left = { xshift = -5.000 mm, yshift = 0.000 mm },
		boxed title style = { boxrule = 0.000 pt, sharp corners = all },
		colbacktitle = PaleVioletRed3!50,
		coltitle = black,
		fonttitle = \bfseries,
		varwidth boxed title,
		colback = WordPinkAccent1Lighter80!12,
		colframe = WordPinkAccent1Darker50,
		sharp corners = all,
		toprule = 0.000 mm,
		bottomrule = 0.500 mm,
		leftrule = 0.500 mm,
		rightrule = 0.000 mm,
		title = {Συμπέρασμα\if\relax\detokenize{#1}\relax\else~#1\fi},
	}
\newcounter{MyCorollary}[section]
\renewcommand{\theMyCorollary}{\thesection.\arabic{MyCorollary}}
\newtcolorbox{corollary} [ 1 ] [ ]
	{
		breakable,
		enhanced,
		enhanced jigsaw,
		skin = enhanced,
		attach boxed title to top left = { xshift = -5.000 mm, yshift = 0.000 mm },
		boxed title style = { boxrule = 0.000 pt, sharp corners = all },
		colbacktitle = RedPurple!90!black,
		coltitle = white,
		fonttitle = \bfseries,
		varwidth boxed title,
		colback = RedPurple!03,
		colframe = RedPurple,
		sharp corners = all,
		toprule = 0.000 mm,
		bottomrule = 0.500 mm,
		leftrule = 0.500 mm,
		rightrule = 0.000 mm,
		code = { \refstepcounter{MyCorollary} },
		title = {Corollary~\theMyCorollary:\if\relax\detokenize{#1}\relax\else~#1\fi},
	}
\newtcolorbox{corollary*} [ 1 ] [ ]
	{
		breakable,
		enhanced,
		enhanced jigsaw,
		skin = enhanced,
		attach boxed title to top left = { xshift = -5.000 mm, yshift = 0.000 mm },
		boxed title style = { boxrule = 0.000 pt, sharp corners = all },
		colbacktitle = RedPurple!90!black,
		coltitle = white,
		fonttitle = \bfseries,
		varwidth boxed title,
		colback = RedPurple!03,
		colframe = RedPurple,
		sharp corners = all,
		toprule = 0.000 mm,
		bottomrule = 0.500 mm,
		leftrule = 0.500 mm,
		rightrule = 0.000 mm,
		title = {Corollary\if\relax\detokenize{#1}\relax\else~#1\fi},
	}
\newcounter{MyDefinition}[section]
\renewcommand{\theMyDefinition}{%
	\number\numexpr\value{section}\relax.%
\ifnum\value{MyDefinition}<10 \else\ifnum\value{MyDefinition}<100 \fi\fi\arabic{MyDefinition}}
\newtcolorbox{definition} [ 1 ] [ ]
	{
		breakable,
		enhanced,
		enhanced jigsaw,
		skin = enhanced,
		attach boxed title to top left = { xshift = -5.000 mm, yshift = 0.000 mm },
		boxed title style = { boxrule = 0.000 pt, sharp corners = all },
		colbacktitle = SkyBlue!70,
		coltitle = SkyBlue!30!black,
		fonttitle = \bfseries,
		varwidth boxed title,
		colback = SkyBlue!15,
		colframe = SkyBlue,
		sharp corners = all,
		toprule = 0.000 mm,
		bottomrule = 0.500 mm,
		leftrule = 0.500 mm,
		rightrule = 0.000 mm,
		code = { \refstepcounter{MyDefinition} },
		title = {Definition~\theMyDefinition:\if\relax\detokenize{#1}\relax\else~#1\fi},
	}
\newtcolorbox{definition*} [ 1 ] [ ]
	{
		breakable,
		enhanced,
		enhanced jigsaw,
		skin = enhanced,
		attach boxed title to top left = { xshift = -5.000 mm, yshift = 0.000 mm },
		boxed title style = { boxrule = 0.000 pt, sharp corners = all },
		colbacktitle = SkyBlue!70,
		coltitle = SkyBlue!30!black,
		fonttitle = \bfseries,
		varwidth boxed title,
		colback = SkyBlue!15,
		colframe = SkyBlue,
		sharp corners = all,
		toprule = 0.000 mm,
		bottomrule = 0.500 mm,
		leftrule = 0.500 mm,
		rightrule = 0.000 mm,
		title = {Definition\if\relax\detokenize{#1}\relax\else~#1\fi},
	}
\newcounter{MyExample}[section]
\renewcommand{\theMyExample}{%
	\number\numexpr\value{section}-1\relax.%
\ifnum\value{MyExample}<10 0\else\ifnum\value{MyExample}<100 \fi\fi\arabic{MyExample}}
\newtcolorbox{example} [ 1 ] [ ]
	{
		breakable,
		enhanced,
		enhanced jigsaw,
		skin = enhanced,
		attach boxed title to top left = { xshift = -5.000 mm, yshift = 0.000 mm },
		boxed title style = { boxrule = 0.000 pt, sharp corners = all },
		colbacktitle = WordAquaAccent1Darker25,
		coltitle = white,
		fonttitle = \bfseries,
		varwidth boxed title,
		colback = WordAquaAccent1Lighter80!40,
		coltext = WordAquaAccent1Darker25!50!black,
		colframe = WordAquaAccent1Darker25,
		sharp corners = all,
		toprule = 0.000 mm,
		bottomrule = 0.500 mm,
		leftrule = 0.500 mm,
		rightrule = 0.000 mm,
		code = { \refstepcounter{MyExample} },
		title = {Example~\theMyExample:\if\relax\detokenize{#1}\relax\else~#1\fi},
	}
\newtcolorbox{example*} [ 1 ] [ ]
	{
		breakable,
		enhanced,
		enhanced jigsaw,
		skin = enhanced,
		attach boxed title to top left = { xshift = -5.000 mm, yshift = 0.000 mm },
		boxed title style = { boxrule = 0.000 pt, sharp corners = all },
		colbacktitle = WordAquaAccent1Darker25,
		coltitle = white,
		fonttitle = \bfseries,
		varwidth boxed title,
		colback = WordAquaAccent1Lighter80!25,
		colframe = WordAquaAccent1Darker25,
		sharp corners = all,
		toprule = 0.000 mm,
		bottomrule = 0.500 mm,
		leftrule = 0.500 mm,
		rightrule = 0.000 mm,
		title = {Example\if\relax\detokenize{#1}\relax\else~#1\fi},
	}
\newcounter{MyLemma}[section]
\renewcommand{\theMyLemma}{\thesection.\arabic{MyLemma}}
\newtcolorbox{lemma} [ 1 ] [ ]
	{
		breakable,
		enhanced,
		enhanced jigsaw,
		skin = enhanced,
		attach boxed title to top left = { xshift = -5.000 mm, yshift = 0.000 mm },
		boxed title style = { boxrule = 0.000 pt, sharp corners = all },
		colbacktitle = PaleVioletRed3!50,
		coltitle = black,
		fonttitle = \bfseries,
		varwidth boxed title,
		colback = WordPinkAccent1Lighter80!12,
		colframe = WordPinkAccent1Darker50,
		sharp corners = all,
		toprule = 0.000 mm,
		bottomrule = 0.500 mm,
		leftrule = 0.500 mm,
		rightrule = 0.000 mm,
		code = { \refstepcounter{MyLemma} },
		title = {Lemma~\the\theMyLemma:\if\relax\detokenize{#1}\relax\else~#1\fi},
	}
\newtcolorbox{lemma*} [ 1 ] [ ]
	{
		breakable,
		enhanced,
		enhanced jigsaw,
		skin = enhanced,
		attach boxed title to top left = { xshift = -5.000 mm, yshift = 0.000 mm },
		boxed title style = { boxrule = 0.000 pt, sharp corners = all },
		colbacktitle = PaleVioletRed3!50,
		coltitle = black,
		fonttitle = \bfseries,
		varwidth boxed title,
		colback = WordPinkAccent1Lighter80!12,
		colframe = WordPinkAccent1Darker50,
		sharp corners = all,
		toprule = 0.000 mm,
		bottomrule = 0.500 mm,
		leftrule = 0.500 mm,
		rightrule = 0.000 mm,
		title = {Lemma\if\relax\detokenize{#1}\relax\else~#1\fi},
	}
\newcounter{MyProposition}[section]
\renewcommand{\theMyProposition}{\thesection.\arabic{MyProposition}}
\newtcolorbox{proposition} [ 1 ] [ ]
	{
		breakable,
		enhanced,
		enhanced jigsaw,
		skin = enhanced,
		attach boxed title to top left = { xshift = -5.000 mm, yshift = 0.000 mm },
		boxed title style = { boxrule = 0.000 pt, sharp corners = all },
		colbacktitle = cyan7!50,
		coltitle = black,
		fonttitle = \bfseries,
		varwidth boxed title,
		colback = cyan9!25,
		colframe = cyan5,
		sharp corners = all,
		toprule = 0.000 mm,
		bottomrule = 0.500 mm,
		leftrule = 0.500 mm,
		rightrule = 0.000 mm,
		code = { \refstepcounter{MyProposition} },
		title = {Proposition~\theMyProposition:\if\relax\detokenize{#1}\relax\else~#1\fi},
	}
\newtcolorbox{proposition*} [ 1 ] [ ]
	{
		breakable,
		enhanced,
		enhanced jigsaw,
		skin = enhanced,
		attach boxed title to top left = { xshift = -5.000 mm, yshift = 0.000 mm },
		boxed title style = { boxrule = 0.000 pt, sharp corners = all },
		colbacktitle = cyan7!50,
		coltitle = black,
		fonttitle = \bfseries,
		varwidth boxed title,
		colback = cyan9!25,
		colframe = cyan5,
		sharp corners = all,
		toprule = 0.000 mm,
		bottomrule = 0.500 mm,
		leftrule = 0.500 mm,
		rightrule = 0.000 mm,
		title = {Proposition\if\relax\detokenize{#1}\relax\else~#1\fi},
	}
\newcounter{MyTheorem}[section]
\renewcommand{\theMyTheorem}{%
	\number\numexpr\value{section}-1\relax.%
	\ifnum\value{MyTheorem}<10 0\else\ifnum\value{MyTheorem}<100 \fi\fi\arabic{MyTheorem}
}
\newtcolorbox{theorem} [ 1 ] [ ]
	{
		breakable,
		enhanced,
		enhanced jigsaw,
		skin = enhanced,
		attach boxed title to top left = { xshift = -5.000 mm, yshift = 0.000 mm },
		boxed title style = { boxrule = 0.000 pt, sharp corners = all },
		colbacktitle = WordAquaAccent2Darker25,
		coltitle = white,
		fonttitle = \bfseries,
		varwidth boxed title,
		colback = WordAquaAccent2Lighter80,
		colframe = WordAquaAccent2Darker25,
		sharp corners = all,
		toprule = 0.000 mm,
		bottomrule = 0.500 mm,
		leftrule = 0.500 mm,
		rightrule = 0.000 mm,
		code = { \refstepcounter{MyTheorem} },
		title = {Theorem~\theMyTheorem:\if\relax\detokenize{#1}\relax\else~#1\fi},
	}
\newtcolorbox{theorem*} [ 1 ] [ ]
	{
		breakable,
		enhanced,
		enhanced jigsaw,
		skin = enhanced,
		attach boxed title to top left = { xshift = -5.000 mm, yshift = 0.000 mm },
		boxed title style = { boxrule = 0.000 pt, sharp corners = all },
		colbacktitle = WordAquaAccent2Darker25,
		coltitle = white,
		fonttitle = \bfseries,
		varwidth boxed title,
		colback = WordAquaAccent2Lighter80,
		colframe = WordAquaAccent2Darker25,
		sharp corners = all,
		toprule = 0.000 mm,
		bottomrule = 0.500 mm,
		leftrule = 0.500 mm,
		rightrule = 0.000 mm,
		title = {Theorem\if\relax\detokenize{#1}\relax\else~#1\fi},
	}
\newcounter{mathseed}
\pgfmathsetseed{\arabic{mathseed}}
\pgfdeclarelayer{background}
\pgfsetlayers{background, main}
\pgfdeclaredecoration{irregular fractal line}{init}
{
	\state{init}[width=\pgfdecoratedinputsegmentremainingdistance]
	{
		\pgfpathlineto{\pgfpoint{random*\pgfdecoratedinputsegmentremainingdistance}{(random*\pgfdecorationsegmentamplitude-0.02)*\pgfdecoratedinputsegmentremainingdistance}}
		\pgfpathlineto{\pgfpoint{\pgfdecoratedinputsegmentremainingdistance}{0pt}}
	}
}
\def\tornpaper#1{%
	\ifthenelse{\isodd{\value{mathseed}}}
	{%
		\tikz
		{
			\node[inner sep = 1em] (A) {#1};		
			\begin{pgfonlayer}{background}			
				\fill[paper]						
				\pgfextra{\pgfmathsetseed{\arabic{mathseed}}\addtocounter{mathseed}{1}}%
				{decorate[irregular cloudy border]{decorate{decorate{decorate{decorate[ragged border]{
										(A.north west) -- (A.north east)
				}}}}}}
				-- (A.south east)
				\pgfextra{\pgfmathsetseed{\arabic{mathseed}}}%
				{decorate[irregular spiky border]{decorate{decorate{decorate{decorate[ragged border]{
										-- (A.south west)
				}}}}}}
				-- (A.north west);
			\end{pgfonlayer}
		}
	}
	{%
		\tikz{
			\node[inner sep=1em] (A) {#1};  
			\begin{pgfonlayer}{background}  
				\fill[paper] 
				\pgfextra{\pgfmathsetseed{\arabic{mathseed}}\addtocounter{mathseed}{1}}%
				{decorate[irregular spiky border]{decorate{decorate{decorate{decorate[ragged border]{
										(A.north east) -- (A.north west)
				}}}}}}
				-- (A.south west)
				\pgfextra{\pgfmathsetseed{\arabic{mathseed}}}%
				{decorate[irregular cloudy border]{decorate{decorate{decorate{decorate[ragged border]{
										-- (A.south east)
				}}}}}}
				-- (A.north east);
		\end{pgfonlayer}}
	}
}
\usepackage [ scale = 2 ] {ccicons}
\usepackage{changepage}
\usepackage{standalone}
\title
	{
		A Distributed Quantum Algorithm for Simultaneous Information Transmission from $n$ Senders to $k$ Receivers
	}

\usepackage{orcidlink}
\newcommand{\orcidicon}[1]{\href{https://orcid.org/#1}{\includegraphics[height=\fontcharht\font`\B]{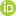}}}

\author
	{
		Theodore Andronikos$^1$\orcidicon{0000-0002-3741-1271}
		and
		Michail Stefanidakis$^1$\orcidicon{0000-0001-7077-1079}
		\\[10 pt]
		$^1$
		Department of Informatics, Ionian University, \\
		7 Tsirigoti Square, 49100 Corfu, Greece; \\
		\{andronikos, mistral\}@ionio.gr
	}
\begin{document}

\maketitle

\begin{abstract}
	In this article, we introduce a novel quantum algorithm that exploits multipartite entanglement to enable one group of participants, the Senders, to collectively convey information to another group, the Receivers. The distinguishing feature of our approach is that the information intended for each Receiver can be reconstructed only by combining messages from all Senders; no individual Sender, nor any proper subset of Senders, can reveal any Receiver’s secret. Moreover, the algorithm transmits the information to all Receivers simultaneously in a single communication round. This parallel exchange is made possible by the intrinsic coordination provided by shared entanglement, eliminating the need for sequential or interactive message passing. Consistent with the paradigm of distributed quantum computing, the algorithm is fully decentralized: all Senders and Receivers are assumed to occupy distinct, spatially separated sites and to operate in parallel. The proposed algorithm offers several significant advantages. First, it supports many-to-many, simultaneous, unidirectional communication with security guarantees. Second, it scales quadratically with the number of participants and linearly with the volume of transmitted information, making it suitable for large-scale distributed networks. Third, it provides strong privacy properties, including anonymity and untraceability: no Receiver obtains any information about the secrets intended for other Receivers, and no Receiver can determine which individual Sender contributed which part of the transmitted data. Finally, the algorithm operates in a fully distributed setting and naturally accommodates participants located in different geographic regions. These privacy and distribution properties are made possible by the non-classical correlations of quantum entanglement, which play a central role in both the security and the efficiency of the algorithm.
	\\[12 pt]
\end{abstract}
\section{Introduction}
\label{sec: Introduction}

In an age defined by digital ubiquity, the defense of privacy and security has transcended mere advocacy to become an imperative woven into the very fabric of individual and collective existence. Far from a peripheral concern, privacy is enshrined as a fundamental constitutional entitlement, a pillar of autonomy that demands unwavering protection across every conceivable context. This recognition has catalyzed the relentless pursuit of sophisticated technical safeguards, propelling the design of resilient algorithms and protocols intended to shield our digital footprints from prying eyes and malicious incursions. Yet, this quest is fraught with formidable complexity, for we stand at the threshold of the quantum era, a revolutionary scientific frontier that portends computational capabilities of staggering magnitude. This nascent, largely untapped power harbors the potential to unravel the very cryptographic foundations upon which modern data security rests, introducing novel algorithms that threaten to render established classical methods obsolete. Among the most salient exemplars of this paradigm shift are Shor’s algorithm, which can efficiently factor large integers in polynomial time, imperiling the integrity of public-key infrastructures, and Grover’s algorithm, which accelerates unstructured search processes and poses a potential risk to symmetric encryption standards such as AES. Thus, the intersection of quantum advancement and privacy preservation crystallizes as a critical battleground, where the promise of unparalleled progress must be meticulously balanced against the urgent necessity of fortifying our digital defenses against an uncertain, yet rapidly approaching, future.

While current quantum architectures still lack the physical qubit count and fault tolerance required to compromise foundational algorithms like RSA \cite{Rivest1978} and ECC \cite{Miller1986, Koblitz1987}, rapid hardware breakthroughs are steadily closing that gap. Leading industry and research players have accumulated an impressive series of milestones along the way.
IBM has steadily pushed its superconducting processors from the 127-qubit Eagle \cite{IBMEagle2021} and the 433-qubit Osprey \cite{IBMOsprey2022} to the 1,121-qubit Condor and the high-performance R2 Heron \cite{IBMCondor2023, IBMHeron2024}.
Google has demonstrated that its quantum processors can outperform state-of-the-art supercomputers on selected tasks \cite{GoogleWillow2024, NatureGoogle2024}.
Microsoft has unveiled the Majorana 1 chip, which exploits topological qubits to achieve enhanced stability and scalability \cite{Aasen2025, Aghaee2025, MicrosoftMajorana2025}.
D-Wave has shown that its quantum annealer can solve problems of genuine scientific importance more efficiently than any classical approach, a landmark for practical quantum applications \cite{King2025, NatureD-Wave2025}.
China's 105-qubit Zuchongzhi 3.0 processor has emerged as a further breakthrough, sharpening the global race in quantum innovation \cite{Gao2025, APSNewsZuchongzhi3.0-2025}.
Additional noteworthy results concern novel design concepts \cite{Cacciapuoti2024, Illiano2024} and hardware advances, especially in photonic platforms \cite{Photonic2024, NuQuantum2024}. Particularly important is the progress in distributed quantum computing: two quantum processors have recently been interconnected through a photonic network so as to operate as a single, unified system \cite{Main2025, OxfordNewsEvents2025}. Together, these developments attest to the growing viability of distributed quantum architectures and to their potential to transform quantum cryptography, secure communication, and large-scale computational problem-solving. Collectively, they chart the rapid maturation of quantum technology and the transformative role it seems destined to play.

The accelerating pace of quantum development makes the collapse of classical cryptographic standards an inevitable milestone, underscoring the urgent need to transition toward quantum cryptography before legacy systems become vulnerable \cite{NIST2023}. From our perspective, the definitive evolutionary endpoint for cryptographic systems is unquestionably quantum cryptography, a domain that has ascended to the forefront of contemporary scientific inquiry, driven by the advantages conferred by quantum mechanical principles—phenomena that not only guarantee the unconditional safeguarding of transmitted information but also revolutionize its efficient propagation through maximally entangled states, a concept utilized by Arthur Ekert's seminal E91 protocol \cite{Ekert1991}. This pioneering demonstration of quantum key distribution, and, particularly, entanglement-based key distribution catalyzed an explosive wave of subsequent protocols \cite{Bennett1992, Gisin2004, inoue2002differential, guan2015experimental, waks2006security, Ampatzis2021}, which in turn led to explorations into related primitives such as quantum secret sharing \cite{Hillery1999, Ampatzis2022}, quantum teleportation \cite{Bennett1993}, secure cloud storage \cite{attasena2017secret, ermakova2013secret}, and quantum blockchain frameworks \cite{cha2021blockchain, Sun2020, Qu2023, Andronikos2023a}. Some recent influential investigations address continuous-variable QKD \cite{Zhang2023a, Huang2021} and study numerous state-of-the-art theoretical and practical questions \cite{Portmann2022, Li2023a, Das2021, Wei2013, Li2023}. With regards to quantum key distribution, a distinctive branch worth mentioning is Quantum Secure Direct Communication \cite{Long2002}, which diverges from typical quantum key distribution by facilitating direct message transmission without requiring a pre-established shared key. The intense dynamism of this line of research is captured by recent surveys \cite{Pan2023, Pan2024}. Another notable direction that aims to achieve the tenets of privacy and security through quantum mechanics, is Quantum Private Comparison, initiated by Yang and Wen in their pioneering work \cite{Yang2009}. Yang and Wen were the first to present a quantum protocol that enables Alice and Bob to find out if their private numbers are equal, without any party gaining additional information in case the numbers are different. This problem can be traced back to the fundamental works \cite{Yao1982, Yao1986} by Yao, wherein the millionaires’ problem was introduced: two millionaires wish to know who is richer, but without divulging any information about the precise amount of their fortune to the other one. Following this line of thought, Boudot \cite{Boudot2001} proposed a classical protocol for the socialist millionaires’ problem, where two millionaires desire to find out if they are equally rich. Yang and Wen's protocol is based on EPR pairs for comparing information with respect to equality, and employs the help of a third party. Since then, many other authors have proposed alternative Quantum Private Comparison protocols that rely on entangled triplets \cite{Liu2011, Tseng2011, Andronikos2024a}. In parallel to these foundational pillars, quantum cryptography has catalyzed a distinct and equally vibrant subdomain dedicated to anonymous communication, where the objective shifts from safeguarding key secrecy to ensuring the utter obscurity of sender and receiver identities within distributed networks. This parallel trajectory was initiated by Boykin's 2002 proposal, which ingeniously employed EPR pairs and quantum teleportation to enable anonymous classical information transfer \cite{Boykin2002}; subsequently, Christandl and Wehner devised a protocol for anonymous qubit distribution that cleverly circumvented the no-cloning theorem by ensuring no single honest party possessed the complete qubit state \cite{Christandl2005}. Bouda and Sprojcar later eliminated the dependency on pre-shared trusted states \cite{Bouda2007}, while Brassard, Tapp, and Broadbent fortified the framework with information-theoretically secure fail-safe teleportation mechanisms \cite{Brassard2007, Broadbent2007}. Subsequent refinements introduced nonmaximally entangled channels \cite{Shimizu2009}, single-photon CNOT-based schemes \cite{Wang2010}, and public-receiver models leveraging DC-Nets \cite{Shi2011}; recognizing inherent vulnerabilities in these earlier approaches, Wang and Zhang proposed critical enhancements to safeguard sender anonymity against internal adversaries \cite{Wang2014}. A significant shift toward multipartite correlations emerged with Rahaman and Kar's solutions to the Dining Cryptographers and Anonymous Veto problems utilizing GHZ states and the GHZ paradox \cite{Rahaman2015}, subsequently streamlined by Hameedi et al. via a one-way sequential single-qubit protocol \cite{Hameedi2017}. The most recent wave of contributions, including Li et al.'s single particle framework \cite{Li2021}, Mishra et al.'s comprehensive series of Quantum Anonymous Veto protocols \cite{Mishra2022}, and the latest entanglement-based scheme for the Dining Cryptographers problem introduced by Karananou \cite{Karananou2024}, collectively illustrate the maturation and growing sophistication of anonymity-preserving quantum communication systems, solidifying quantum cryptography not merely as a theoretical curiosity, but as an expansive and rapidly maturing ecosystem poised to enhance the essence of secure and private digital interaction.

In this paper, we introduce an innovative quantum algorithm designed to harness the unique properties of quantum entanglement for secure, collective information dissemination. At its core, the algorithm enables a coordinated ensemble of participants, referred to as the ``Senders,'' to jointly convey sensitive data to a separate ensemble of recipients, known as the ``Receivers.'' This approach transforms traditional point-to-point communication into a sequence of synchronized quantum interactions, where the entangled states serve as the invisible threads binding the transmission together.

What sets this algorithm apart from prior quantum algorithms for secure data transfer is its fusion of entanglement with collective encoding. In conventional methods, security often relies on pairwise exchanges or sequential verifications, which can introduce vulnerabilities or inefficiencies in multiparty scenarios. Here, however, the novelty lies in the interdependent nature of the encoded secrets: each Receiver's clandestine information is distributed across all Senders in such a way that no single Sender's contribution reveals meaningful information on its own. Reconstruction of any individual secret demands the aggregation of every Sender's quantum message, effectively rendering partial intercepts useless. This threshold-like mechanism not only bolsters security but also enforces a natural form of collusion resistance among the Senders themselves. Furthermore, this information transmission unfolds in a single, parallel communication round, orchestrated without the need for iterative handshakes or centralized coordination. All Receivers decrypt their respective secrets concurrently, leveraging the inherent correlations of the entangled multipartite state. This parallelism minimizes latency, making the algorithm particularly suited for real-time applications in quantum networks, such as distributed sensing or collaborative AI in quantum-enhanced environments. True to the principles of Distributed Quantum Computing, our algorithm is inherently decentralized, presupposing that Senders and Receivers operate from spatially separated nodes, potentially across global quantum internet infrastructures.

To make this elaborate algorithm more accessible, we cast it as a quantum game starring the familiar figures of Alice, Bob, Charlie, and their peers, drawing on the engaging and intuitive character of games to demystify intricate quantum concepts. The game-theoretic approach has proven effective in different  unconventional settings, including quantum cryptographic protocols \cite{Bennett1984, Ampatzis2021, Ampatzis2022,  Ampatzis2023, Andronikos2023, Andronikos2023a, Andronikos2023b, Karananou2024, Andronikos2024, Andronikos2024a, Andronikos2024b, Andronikos2025, Andronikos2025c}, quantum classification of functions \cite{Andronikos2025a, Andronikos2025b}, and bio-inspired evolutionary games \cite{Kastampolidou2020, Kastampolidou2021, Kastampolidou2023}. There are situations where quantum games, popularized since 1999 \cite{Meyer1999, Eisert1999}, often outperform classical strategies \cite{Andronikos2018, Andronikos2021, Andronikos2022a}, as exemplified by the Prisoners’ Dilemma \cite{Eisert1999} and other abstract games \cite{Koh2024}. Let us note that in a way quantum games can also prove useful in function classification, especially for functions exhibiting specific properties. In a certain sense, the Deutsch-Jozsa algorithm \cite{Deutsch1992} pioneered this field, followed by extensions such as multidimensional variants \cite{Cleve1998}, generalizations of balanced functions \cite{Chi2001, Holmes2003}, and further extension \cite{Ballhysa2004, Qiu2018, OssorioCastillo2023}. Recent works such as \cite{Andronikos2025a} and \cite{Andronikos2025b} targeted imbalanced functions, proposing the Boolean Quantum Classifiers for classifying functions with specific behavioral patterns. For a very recent probabilistic analysis of the classification outcomes with respect to the Hamming distance see also \cite{Andronikos2026}. On contemporary quantum computers performing classification tasks, noise flattens training landscapes \cite{Wang2021} without restoring trainability in general. Benchmarks of annealers and hybrid solvers show that the formulation of a problem for the available hardware determines its qubit count and the validity of its solutions \cite{Papalitsas2019, Stogiannos2022}. Many algorithms assume the form of a quantum game featuring Alice and Bob, using the engaging nature of games to clarify complex concepts. There is a considerable number of classical systems can be transformed into quantum versions, including political frameworks, as demonstrated in recent studies \cite{Andronikos2022}. Games can be useful also in the study of biological systems, a trend that has gathered momentum during the last decade \cite{Theocharopoulou2019, Kastampolidou2020a, Kostadimas2021}. Let us also mention that quantum information science is also applied to network security for the detection of attacks, typically by employing quantum machine-learning (QML) models trained on network traffic \cite{Kaissar2026, Thomos2026}.

\textbf{Contribution.}
This work builds upon the strengths of prior research \cite{Andronikos2023b, Karananou2024, Andronikos2025c}, retaining their key advantages: a streamlined implementation in which all players within each of the two groups execute identical quantum circuits; robust privacy and anonymity; and scalability, quadratic in the number of participants and linear in the volume of anonymous information that can be transmitted.

\begin{itemize}
	\item	[ \textcolor{WordAquaAccent1Darker25} \faPeopleGroup ]
	\textbf{Many-to-Many Simultaneous Unidirectional Information Transmission.}
	Unlike bilateral protocols that struggle with scalability in group settings, our algorithm supports simultaneous, one-way broadcasts from multiple Senders to multiple Receivers. Consider, for example, a quantum-secured financial consortium in which several banks (Senders) simultaneously transmit encrypted market forecasts to a diverse group of analysts (Receivers) within a single entangled exchange. Each forecast remains individually tailored yet is collectively protected. This multicast capability reduces bandwidth overhead and improves throughput in bandwidth-constrained quantum channels.
	\item	[ \textcolor{WordAquaAccent1Darker25} \faMask ]
	\textbf{Robust Anonymity, Privacy, and Untraceability.}
	Privacy is enforced at every layer of the design. No Receiver obtains any information about another Receiver’s secret, because the entangled encoding isolates individual payloads. Likewise, Receivers cannot attribute specific data fragments to individual Senders, owing to the nature of the entanglement distribution. This untraceability resists traffic-analysis attacks in which an adversary might otherwise correlate message timing or volume to infer relationships among participants. Potential applications include the protection of whistleblower networks and the support of anonymous voting in quantum-secure systems.
	\item	[ \textcolor{WordAquaAccent1Darker25} \faGlobe ]
	\textbf{Fully Distributed Operation Across Geographically Dispersed Participants.}
	Embracing the reality of modern quantum systems, the algorithm accommodates participants scattered across arbitrary locations, such as satellite relays or edge nodes in a quantum mesh. This geographic flexibility paves the way for applications in a distributed environment.
\end{itemize}

Ultimately, these advantages stem from the profound leverage of quantum entanglement, which not only distributes risk but amplifies the collective strength of the participants. We hope that our algorithm will enhance secure group communication in the quantum era leading to resilient, privacy-preserving algorithms for tomorrow's interconnected quantum world.

\subsection*{Organization}
\label{subsec: Organization}

This article is organized in the following way. Section \ref{sec: Introduction} introduces the topic and provides references to relevant literature.

\section{Entanglement generation \& distribution}
\label{sec: Entanglement Generation & Distribution}
\subsection{Assumptions \& layout}
\label{subsec: Assumptions & Layout}

We begin by establishing the structural setup and core assumptions governing the participants and operational mechanics of the proposed Distributed Quantum Algorithm for Simultaneous Information Transmission from $n$ Senders to $k$ Receivers (henceforth, referred to as $\text{DQASIT}_{ n, k }$). Formulated as an $(n + k)$-player quantum game, the algorithm partitions participants into two distinct sets, each operating under well-defined capabilities and strategic objectives. The foundational properties of this distributed setting are outlined below.

\begin{MyInfoBox}
[Assumptions]
	\begin{enumerate}
		[ left = 0.500 cm, labelsep = 0.750 cm, start = 1 ]
		\renewcommand \labelenumi { (\textbf{A}$_{ \theenumi }$) }
		\item
		\textbf{Ideal quantum channels.}
		In accordance with standard theoretical quantum algorithms, we assume access to noise-free, loss-less quantum channels. Abstracting away physical impairments, such as environmental decoherence, channel noise, and photon loss, allows us to rigorously evaluate the algorithm's foundational mechanics and theoretical security bounds independent of current hardware limitations.
		\item
		\textbf{Authenticated classical communication.}
		Public classical channels are assumed to be open to eavesdropping but completely immune to message tampering or impersonation. Guaranteeing the origin and integrity of classical broadcasts is a fundamental prerequisite for multiparty quantum protocols, typically realized in practice through digital signatures or message authentication codes.
		\item
		\textbf{Spatially distributed architecture.}
		The $\text{DQASIT}_{ n, k }$ algorithm operates across $n + k$ geographically separated participants, usually referred to as players. This distributed execution is facilitated by shared multiparty quantum entanglement, which provides strong non-local correlations regardless of the physical distance between participants.
		\item
		\textbf{Senders \& Receivers.}
		Participants are divided into $n$ Senders ($\text{Alice}_{ 0 }, \dots, \text{Alice}_{ n - 1 }$) and $k$ Receivers ($\text{Charlie}_{ 0 }, \dots, \text{Charlie}_{ k - 1 }$). The secret message intended for each Receiver is distributed across all Senders such that no individual Sender holds sufficient information to deduce the underlying payload. Successful reconstruction requires aggregating the quantum shares from each Sender, rendering partial intercepts useless. Specifically, if $\mathbf{ s }_{ i \leftarrow j }$ denotes the \emph{partial secret message} that $\text{Alice}_{ j }$, $0 \leq j \leq n - 1$, transmits to $\text{Charlie}_{ i }$, $0 \leq i \leq k - 1$, the \emph{complete secret message} intended for $\text{Charlie}_{ i }$ is recovered by computing the bitwise XOR (addition modulo 2) of all $n$ vectors $\mathbf{ s }_{ i \leftarrow 0 }, \dots, \mathbf{ s }_{ i \leftarrow n - 1 }$:
			\begin{align}
				\mathbf{ s }_{ i }
				\coloneq
				\mathbf{ s }_{ i \leftarrow 0 }
				\oplus
				\dots
				\oplus
				\mathbf{ s }_{ i \leftarrow n - 1 }
				\ .
				\tag{$\star$}
			\end{align}
		Without loss of generality, we shall also assume that all partial secret messages $\mathbf{ s }_{ i \leftarrow j }$, $0 \leq i \leq k - 1, 0 \leq j \leq n - 1$, have the same length $m$.
		\item
		\textbf{The Coordinator.}
		One of the $n + k$ players is randomly selected to assume the role of the \emph{Coordinator}. The Coordinator is endowed with additional quantum resources, enabling her to generate entangled $n + k$-tuples and uniformly distribute them via quantum channels to all $n + k$ players (including herself), according to the Uniform Entanglement Distribution Scheme of Definition \ref{def: Uniform Entanglement Distribution Scheme}. It is worth emphasizing that the Coordinator does not learn any of the secrets.
	\end{enumerate}
\end{MyInfoBox}

Adopting ideal quantum channels does not diminish the importance of practical deployment challenges. Physical implementation must eventually address channel attenuation, decoherence, and scalability through quantum error correction and entanglement purification. While incorporating these fault-tolerant mechanisms lies outside the scope of this baseline study, our theoretical model establishes the benchmark required for such future extensions. Combined with authenticated classical links, these assumptions provide a clean framework to formally establish correctness and security, serving as a key baseline for bridging theoretical quantum protocols and physical realizations.

\subsection{GHZ entanglement}
\label{subsec: GHZ Entanglement}

In the literature, the prime example of maximal entanglement for multipartite systems composed of $r \geq 3$ qubits is the $\ket{ GHZ_{ r } }$ state. This state entangles $r$ spatially separated qubits, and its structure is defined by equation \eqref{eq: Extended General $ket{ GHZ_{ r } }$ State}.

\begin{align}
	\label{eq: Extended General $ket{ GHZ_{ r } }$ State}
	\ket{ GHZ_{ r } }
	=
	\frac
	{
		\ket{ 0 }_{ r - 1 } \ket{ 0 }_{ r - 2 } \dots \ket{ 0 }_{ 0 }
		+
		\ket{ 1 }_{ r - 1 } \ket{ 1 }_{ r - 2 } \dots \ket{ 1 }_{ 0 }
	}
	{ \sqrt{ 2 } }
	\ .
\end{align}

To emphasize the entanglement of $r$ distinct qubits, we employ indices $i$, $0 \leq i \leq r - 1$, where $\ket{ \cdot }_{ i } $ means that the qubit in question belongs to the $i$-th player. Qubits assigned to named participants, like Alice, Charlie, and so on, are designated as $\ket{ \cdot }_{ A }$, $\ket{ \cdot }_{ B }$, and so forth. Modern quantum computers, including IBM’s advanced systems \cite{IBMOsprey2022, IBMCondor2023, IBMHeron2024}, are capable of preparing $\ket{ GHZ_{ r } }$ states using fundamental quantum operations like Hadamard and CNOT gates. Remarkably, the preparation of these states is highly efficient, requiring only $\lg r$ steps \cite{Cruz2019}. For a deeper exploration of entanglement, readers are directed to comprehensive resources such as \cite{Nielsen2010, Yanofsky2013, Wong2022}. For the $\text{DQASIT}_{ n, k }$ algorithm, a single $\ket{ GHZ_{ r } }$ tuple is insufficient; instead, we utilize a compound system comprising $p$ such tuples, as described by equation \eqref{eq: p-Fold Extended General $ket{ GHZ_{ r } }$ State}. This configuration enables our algorithm to handle complex, distributed quantum communication tasks.

\begin{align}
	\label{eq: p-Fold Extended General $ket{ GHZ_{ r } }$ State}
	\ket{ GHZ_{ r } }^{ \otimes p }
	&=
	2^{ - \frac { p } { 2 } }
	\sum_{ \mathbf{ x } \in \mathbb{ B }^{ p } }
	\ket{ \mathbf{ x } }_{ r - 1 } \dots \ket{ \mathbf{ x } }_{ 0 }
	\ .
\end{align}

\noindent
In equation \eqref{eq: p-Fold Extended General $ket{ GHZ_{ r } }$ State}, boldface $\mathbf{ x }$ denotes bit vectors, i.e., finite sequences of $p$ bits: $\mathbf{ x } = x_{ p - 1 } \dots x_{ 0 }$. The zero bit vector $\mathbf{ 0 }$ contains only zeros, i.e., $\mathbf{ 0 } = 0 \dots 0$. The binary set $\mathbb{ B } = \{ 0, 1 \}$ represents a single bit's possible states. To enhance readability, bit vectors $\mathbf{ x } \in \mathbb{ B }^{ p }$ are denoted in boldface, as opposed to single bits $x \in \mathbb{ B }$.

\subsection{The Uniform Entanglement Distribution Scheme}
\label{subsec: The Uniform Entanglement Distribution Scheme}

The physical implementation of the $\text{DQASIT}_{ n, k }$ algorithm assumes a compound system consisting of multiple local quantum circuits. Neither the number of these circuits nor their size in qubits is subject to a theoretical limit; in practice, however, both are constrained by the available hardware. The algorithm takes advantage of the entanglement between corresponding qubits across all quantum registers. This entanglement is achieved by employing the Uniform Entanglement Distribution Scheme, adapted from \cite{Andronikos2024b, Andronikos2025c} and formally defined
in Definition~\ref{def: Uniform Entanglement Distribution Scheme}.

\begin{definition}
	[Uniform Entanglement Distribution Scheme]
	\label{def: Uniform Entanglement Distribution Scheme}
	For integers $r \geq 2$ and $p \geq 1$, the Uniform Distribution Scheme with parameters $r$ and $p$ is defined by the following two conditions:
	\begin{itemize}
		\item	
		there are $r$ parties, each holding a quantum register of $p$ qubits; and
		\item	
		for every position $l$, where $0 \leq l \leq p - 1$, the $r$ qubits in the $l$-th position across all registers are jointly prepared in the $\ket{ GHZ_{ r } }$ state.
	\end{itemize}
	Equivalently, the joint state of all registers is given by formula \eqref{eq: p-Fold Extended General $ket{ GHZ_{ r } }$ State}, and qubits at different positions are not entangled with one another.
\end{definition}

This entanglement scheme establishes a robust correlation among the quantum registers by ensuring that their corresponding qubits are entangled in the $\ket{ GHZ_{ r } }$ state. A visual representation of this configuration is illustrated in Figure \ref{fig: Uniform Entanglement Distribution Scheme}.

\begin{MyColoredEnvironment}
	\begin{figure}[H]
		\centering
		\begin{tikzpicture} [ scale = 1.000, transform shape ]
			\pgfmathsetmacro \ColumnSep  { 2.000 }   
			\pgfmathsetmacro \RowSep     { 2.100 }   
			\pgfmathsetmacro \LastColumn { 3 }       
			\pgfmathsetmacro \TopRow     { 4 }       
			\pgfmathsetmacro \DotsRow    { 2 }       
			\pgfmathsetmacro \LabelX     { - 1.800 } 
			\pgfmathsetmacro \BandMargin { 0.900 }   
			\pgfmathsetmacro \Top        { \TopRow * \RowSep }            
			\pgfmathsetmacro \BandHeight { \Top + 2 * \BandMargin }       
			\pgfmathsetmacro \CenterX    { \LastColumn * \ColumnSep / 2 } 
			\tikzset
			{
				qubit/.style = { circle, minimum size = 12.000 mm, semithick, font = \footnotesize, shade, inner color = white },
				QR label/.style = { minimum width = 16.000 mm },
				ghz band/.style = { rectangle, rounded corners = 6.000 pt, minimum width = 4.000 mm, minimum height = \BandHeight cm },
				ghz tag/.style = { rectangle, rounded corners = 6.000 pt, anchor = south },
			}
			%
			%
			%
			\foreach \Row / \Position in { r - 1 / 0, r - 2 / 1, 1 / 3, 0 / 4 }
			{
				\node [ QR label ] at ( \LabelX , { \Position * \RowSep } ) { $QR_{ \Row } \colon$ };
				\foreach \Column/\Color/\Content in
				{
					0/RedPurple!50/$q_{ p - 1 }^{ \Row }$,
					1/WordAquaLighter60/\large \dots,
					2/GreenLighter2!50/$q_{ 1 }^{ \Row }$,
					3/WordBlueVeryLight/$q_{ 0 }^{ \Row }$
				}
				{
					\node [ qubit, outer color = \Color ] at ( { \Column * \ColumnSep } , { \Position * \RowSep } ) { \Content };
				}
			}
			\node [ QR label ] at ( \LabelX , { \DotsRow * \RowSep } ) { \Large \vdots };
			\foreach \Column in { 0, 1, 2, 3 }
			{
				\node at ( { \Column * \ColumnSep } , { \DotsRow * \RowSep } ) { \Large \vdots };
			}
			\begin{scope} [ on background layer ]
				\foreach \Column/\Band/\Tag in
				{
					0/RedPurple!15/RedPurple!50,
					2/GreenLighter2!15/GreenLighter2!50,
					3/WordBlueVeryLight!30/WordBlueVeryLight%
				}
				{
					\node [ ghz band, fill = \Band ] at ( { \Column * \ColumnSep } , { \Top / 2 } ) { };
					\node [ ghz tag, fill = \Tag ] at ( { \Column * \ColumnSep } , { \Top + 1.25 * \BandMargin } ) { $\ket{ GHZ_{ r } }$ };
				}
			\end{scope}
			\node
				[
					rectangle,							
					rounded corners = 7.000 pt,			
					minimum width = 10.000 cm,
					minimum height = 1.250 cm,
					thick,								
					inner sep = 5.000 pt,				
					text width = 10.000 cm,				
					align = center,						
					anchor = center,
					font = \sffamily,					
					text = white,						
					shade,
					top color = WordAquaAccent1Darker50,
					bottom color = WordAquaAccent1Darker50,
				]
				at ( \CenterX , { \Top + 3.000 } )
				{ A distributed ensemble of $r$ quantum registers $QR_{ 0 }, \dots, QR_{ r - 1 }$. Each register contains $p$ qubits. The characteristic property of this system is that the qubits in the corresponding positions form a $\ket{ GHZ_{ r } }$ tuple. };
		\end{tikzpicture}
		\caption{Qubits that occupy the same position in the registers $QR_{ 0 }, \dots, QR_{ r - 1 }$ share the same color: each colored band collects the $r$ qubits that are jointly prepared in the $\ket{ GHZ_{ r } }$ state.}
		\label{fig: Uniform Entanglement Distribution Scheme}
	\end{figure}
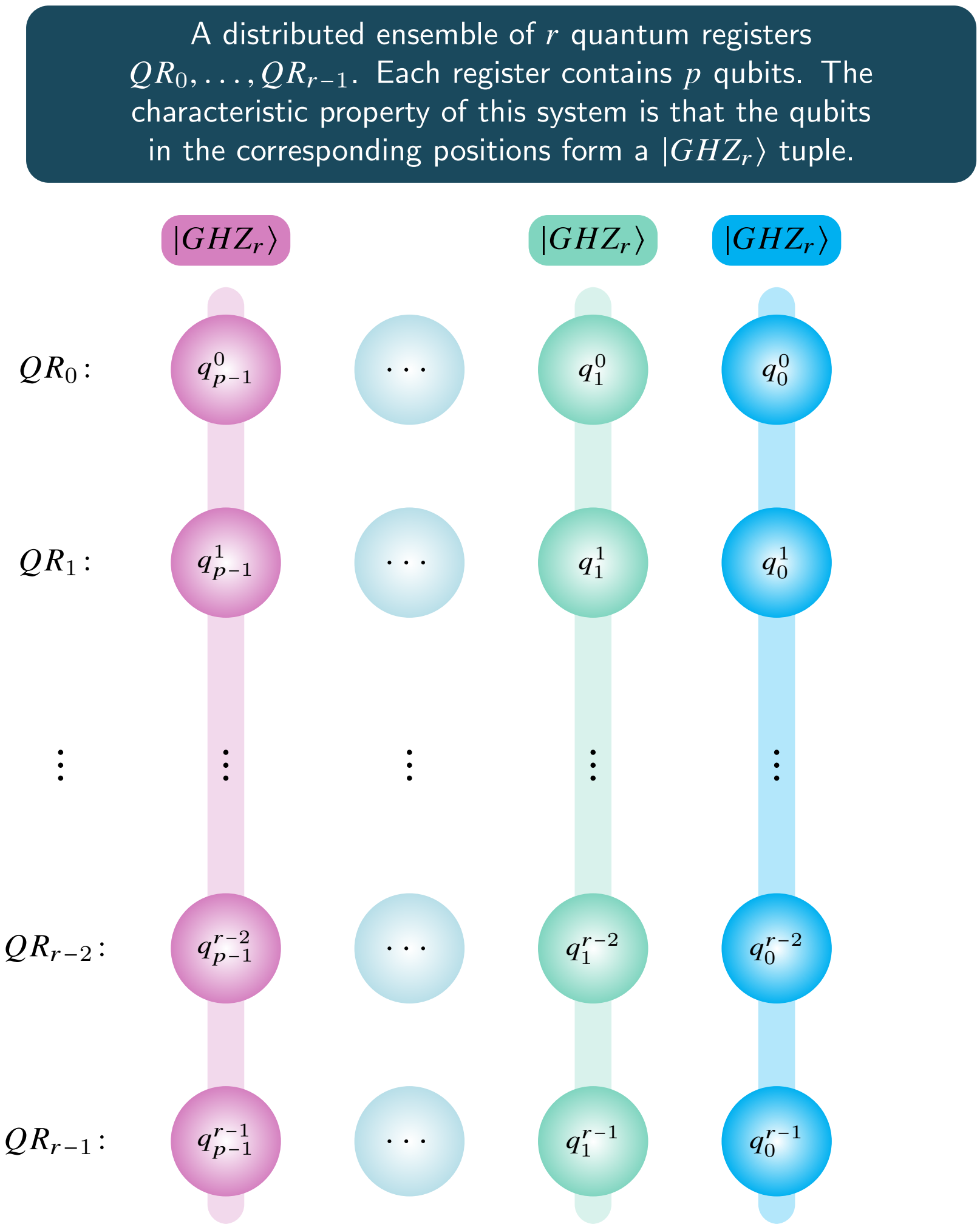
\end{MyColoredEnvironment}

For the practical realization of the $\text{DQASIT}_{ n, k }$ algorithm, an in-game participant, the Coordinator, must generate and distribute the necessary $\ket{ GHZ_{ r } }$ tuples through secure quantum channels. Notably, the physical arrangement of the quantum registers—whether they are co-located within a single facility or distributed across geographically distant locations—does not affect the algorithm's efficacy. The entanglement-induced correlations, facilitated by the $p$ $\ket{ GHZ_{ r } }$ tuples, remain intact regardless of spatial distribution. This unique property of quantum entanglement allows the entire system to function as a unified, cohesive entity, enabling seamless information broadcasting across the network.

\section{Organizing the information in blocks}
\label{sec: Organizing The Information In Blocks}

In this Section, we describe how the $\text{DQASIT}_{ n, k }$ algorithm organizes and stores the information that must be transmitted. $\text{DQASIT}_{ n, k }$ is designed to enable simultaneous, secure, multiparty information transmission, and it achieves this through a hierarchical, block-based organization of the information, which we now introduce.

\begin{definition}
	[Information Organization]
	\label{def: Information Organization}
	$\text{Alice}_{ j }$, $0 \leq j \leq n - 1$, encodes her confidential information intended for $\text{Charlie}_{ i }$, $0 \leq i \leq k - 1$, as a binary string of \emph{fixed} length $m$, called the \emph{partial secret message}, and denoted by $\mathbf{ s }_{ i \leftarrow j }$:
	\begin{align}
		\label{eq: The Partial Secret Message $mathbf{ s }_{ i leftarrow j }$}
		\mathbf{ s }_{ i \leftarrow j }
		\coloneq
		s_{ i \leftarrow j }^{ m - 1 }
		\dots
		s_{ i \leftarrow j }^{ 0 }
		\ ,
	\end{align}
	where $\coloneq$ means ``is defined as.''

	\noindent $\text{Charlie}_{ i }$, $0 \leq i \leq k - 1$, obtains the \emph{complete secret message} intended for him, denoted by $\mathbf{ s }_{ i }$, via addition modulo $2$ of the $n$ partial secret messages $\mathbf{ s }_{ i \leftarrow j }$:
	\begin{align}
		\label{eq: The Complete Secret Message $mathbf{ s }_{ i }$}
		\mathbf{ s }_{ i }
		\coloneq
		\mathbf{ s }_{ i \leftarrow 0 }
		\oplus
		\dots
		\oplus
		\mathbf{ s }_{ i \leftarrow n - 1 }
		\ .
		\tag{$\star$}
	\end{align}
	$\text{Alice}_{ j }$, $0 \leq j \leq n - 1$, organizes the collection of her partial secret messages $\mathbf{ s }_{ i \leftarrow j }$, $0 \leq i \leq k - 1$, into one \emph{aggregated secret message} $\mathbf{ a }_{ j }$, consisting of $k$ blocks, enumerated $0$ to $k - 1$ from right to left. Block $i$ contains the partial secret message $\mathbf{ s }_{ i \leftarrow j }$ intended for $\text{Charlie}_{ i }$. This arrangement is formalized by equation \eqref{eq: Aggregated Secret Message $mathbf{ a }_{ j }$} and visualized in Figure \ref{fig: Information Organization}.
	\begin{align}
		\label{eq: Aggregated Secret Message $mathbf{ a }_{ j }$}
		\begin{+array}
			[ t ]
			{
				colspec = { Q [ l ] Q [ c ] Q [ c ] Q [ c ] Q [ c ] },
				colsep  = 1.000 mm,
				rowsep  = 0.500 mm,
			}
			\mathbf{ a }_{ j } \coloneq &
			\underbrace { \colorbox {WordAquaAccent1Lighter40} { $s_{ k - 1 \leftarrow j }^{ m - 1 } \dots s_{ k - 1 \leftarrow j }^{ 0 }$ } }_{ \text{ Block } k - 1 } &
			\cdots &
			\underbrace { \colorbox {WordAquaAccent1Lighter60} { $s_{ 1 \leftarrow j }^{ m - 1 } \dots s_{ 1 \leftarrow j }^{ 0 }$ } }_{ \text{ Block } 1 } &
			\underbrace { \colorbox {WordAquaAccent1Lighter80} { $s_{ 0 \leftarrow j }^{ m - 1 } \dots s_{ 0 \leftarrow j }^{ 0 }$ } }_{ \text{ Block } 0 }
			\\
			\mathbf{ a }_{ j } \coloneq &
			\overset { \downarrow } { \colorbox {WordAquaAccent2Lighter40} { $\mathbf{ s }_{ k - 1 \leftarrow j }$ } } &
			\cdots &
			\overset { \downarrow } { \colorbox {WordAquaAccent2Lighter60} { $\mathbf{ s }_{ 1 \leftarrow j }$ } } &
			\overset { \downarrow } { \colorbox {WordAquaAccent2Lighter80} { $\mathbf{ s }_{ 0 \leftarrow j }$ } }
			\mathrlap{\ .}
		\end{+array}
	\end{align}
\end{definition}

\begin{MyColoredEnvironment}
	\begin{figure}[H]
		\centering
		\begin{tikzpicture} [ scale = 1.000, transform shape ]
			\pgfmathsetmacro \ColumnSep  { 0.825 }   
			\pgfmathsetmacro \BlockGap   { 1.250 }   
			\pgfmathsetmacro \RowSep     { 3.250 }   
			\pgfmathsetmacro \BlockSize  { 4 }       
			\pgfmathsetmacro \NumBlocks  { 4 }       
			\pgfmathsetmacro \LastRow    { 2 }       
			\pgfmathsetmacro \RowCIR     { 0 }       
			\pgfmathsetmacro \RowAIR     { 1 }       
			\pgfmathsetmacro \RowBits    { 2 }       
			\pgfmathsetmacro \BandTop    { 1.000 }   
			\pgfmathsetmacro \BandBelow  { 1.000 }   
			\pgfmathsetmacro \LabelRise  { 1.400 }   
			\pgfmathsetmacro \BraceDrop  { 0.600 }   
			\pgfmathsetmacro \TitleDrop  { 1.000 }   
			\pgfmathsetmacro \BlockWidth { ( \BlockSize - 1 ) * \ColumnSep }              
			\pgfmathsetmacro \BlockPitch { \BlockWidth + \BlockGap }                      
			\pgfmathsetmacro \RegWidth   { ( \NumBlocks - 1 ) * \BlockPitch + \BlockWidth } 
			\pgfmathsetmacro \CenterX    { \RegWidth / 2 }                                
			\pgfmathsetmacro \BandPad    { \ColumnSep / 2 + 0.150 }                       
			\pgfmathsetmacro \BandBottom { - \LastRow * \RowSep - \BandBelow }            
			\tikzset
			{
				bitcell/.style = { draw = gray!50, rectangle, minimum size = 0.800 cm, inner sep = 0.000 pt, align = center, font = \scriptsize, line width = 0.400 pt, text height = 1.800 ex, text depth = 0.300 ex },
				circlebit/.style = { draw = none, circle, minimum size = 0.815 cm, inner sep = 0.000 pt, align = center, font = \scriptsize, line width = 0.000 pt, text height = 1.800 ex, text depth = 0.300 ex },
				register title/.style = { shade, top color = WordAquaAccent1Darker50, bottom color = WordAquaAccent1Darker50, rounded corners = 5.000 pt, inner sep = 5.000 pt, text = white, font = \small \bfseries, anchor = north },
				register brace/.style = { WordAquaAccent1Darker50, semithick, decorate, decoration = { brace, mirror, amplitude = 7.000 pt } },
				bit arrow/.style = { draw = LavenderBlush3, line width = 6.000 pt, -{ Stealth [ length = 12.000pt, width = 12.000pt ] }, shorten <= 0.450 cm, shorten >= 0.450 cm },
				qubit link/.style = { draw = purple4, line width = 1.200 pt, decorate, decoration = { coil, aspect = 0.500, segment length = 4.000 pt, amplitude = 3.000 pt }, shorten <= 0.450 cm, shorten >= 0.450 cm },
			}
			\def \BlockList
			{%
				3/WordAquaLighter40/WordAquaLighter40/Block $0$,%
				2/WordBlueVeryLight/WordBlueVeryLight/Block $1$,%
				1/GreenLighter2!50/GreenLighter2/$\dots$,%
				0/RedPurple!50/RedPurple/Block $k{-}1$%
			}
			%
			%
			\foreach \Row/\Shape/\RegSymbol/\RowTitle in
			{
				0/circlebit/m/{ Charlie$_{ i }$'s Quantum Input Register $\text{CIR}_{ i }$ },
				1/circlebit/m/{ Alice$_{ j }$'s Quantum Input Register $\text{AIR}_{ j }$ },
				2/bitcell/m/{ Alice$_{ j }$'s Aggregated Secret Message $\mathbf{ a }_{ j }$ }%
			}
			{
				\foreach \Block/\CellColor/\BaseColor/\BlockLabel in \BlockList
				{
					\foreach \Position/\Content in
					{
						0/$\RegSymbol{-}1$,
						1/$\cdots$,
						2/$1$,
						3/$0$%
					}
					{
						\node
							[ \Shape, shade, outer color = \CellColor, inner color = white ]
							at ( { ( \Block * \BlockPitch + \Position * \ColumnSep ) } , { - \Row * \RowSep } )
							{ \Content };
					}
				}
				\draw
					[ register brace ]
					( { - 0.450 } , { - \Row * \RowSep - \BraceDrop } )
					--
					( { \RegWidth + 0.450 } , { - \Row * \RowSep - \BraceDrop } );
				\node [ register title ] at ( \CenterX , { - \Row * \RowSep - \TitleDrop } ) { \RowTitle };
			}
			\begin{scope} [ on background layer ]
				\foreach \Block/\CellColor/\BaseColor/\BlockLabel in \BlockList
				{
					\draw
						[ fill = \BaseColor!10, draw = none, rounded corners = 10.000 pt ]
						( { \Block * \BlockPitch - \BandPad } , \BandTop )
						rectangle
						( { \Block * \BlockPitch + \BlockWidth + \BandPad } , \BandBottom );
					\node
						[ font = \bfseries, text = \BaseColor!80!black ]
						at ( { \Block * \BlockPitch + \BlockWidth / 2 } , \LabelRise )
						{ \BlockLabel };
					\foreach \Position in { 0, 1, 2, 3 }
					{
						\draw
							[ bit arrow ]
							( { \Block * \BlockPitch + \Position * \ColumnSep } , { - \RowBits * \RowSep } )
							--
							( { \Block * \BlockPitch + \Position * \ColumnSep } , { - \RowAIR * \RowSep } );
						\draw
							[ qubit link ]
							( { \Block * \BlockPitch + \Position * \ColumnSep } , { - \RowAIR * \RowSep } )
							--
							( { \Block * \BlockPitch + \Position * \ColumnSep } , { - \RowCIR * \RowSep } );
					}
				}
			\end{scope}
		\end{tikzpicture}
		\smallskip
		\caption{This figure gives a pictorial representation of the organization of Alice$_{ j }$'s, $0 \leq j \leq n - 1$, aggregated secret message $\mathbf{ a }_{ j }$ into $k$ blocks. This organization is mirrored into all quantum input registers $\text{AIR}_{ i }$, which are also organized into $k$ blocks.
		}
		\label{fig: Information Organization}
	\end{figure}
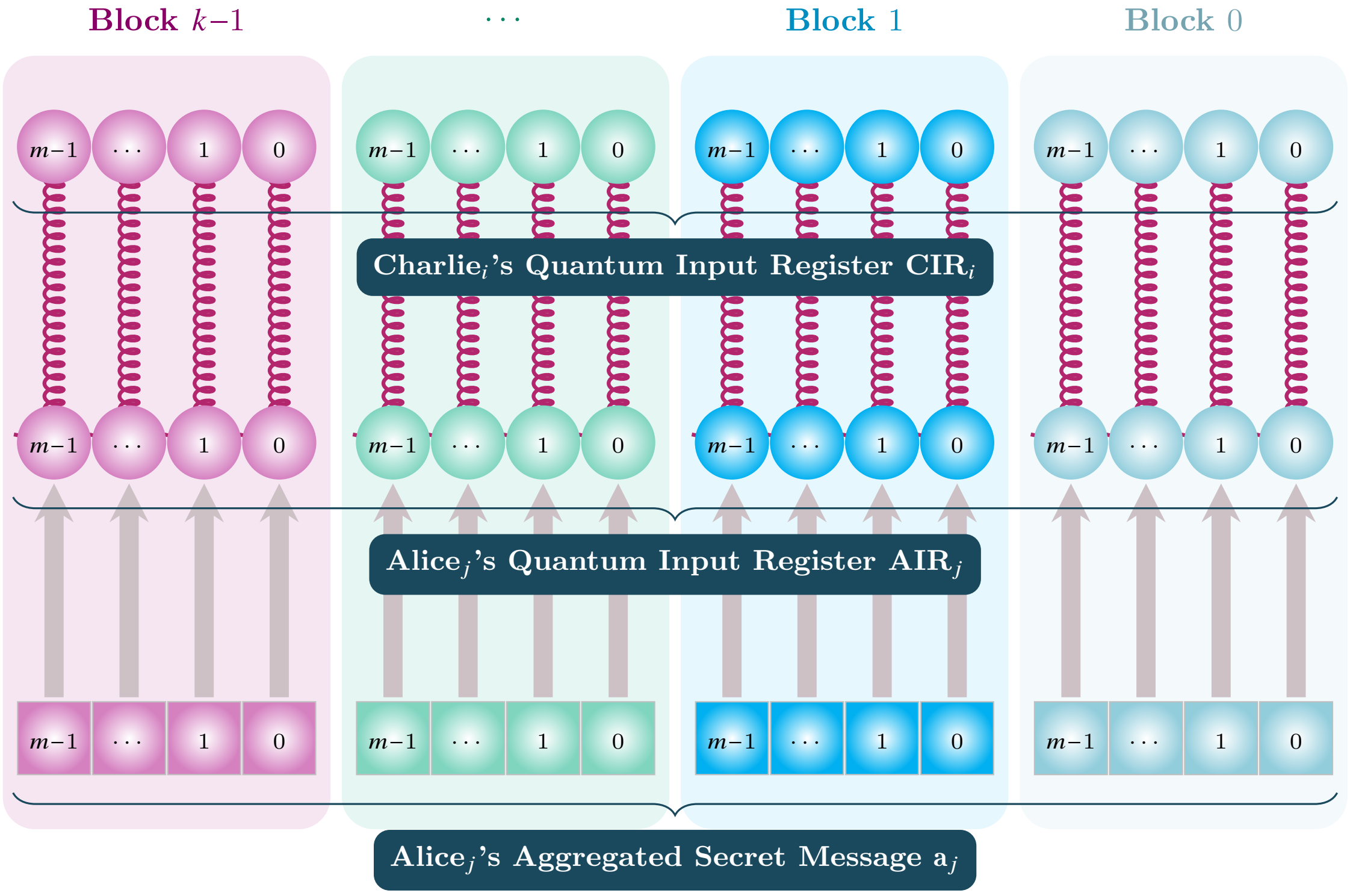
\end{MyColoredEnvironment}

The aggregated secret message $\mathbf{ a }_{ j }$ contains all the $k$ partial secret messages $\mathbf{ s }_{ i \leftarrow j }$, $0 \leq i \leq k - 1$, that Alice$_{ j }$ intends to transmit to all $k$ Receivers. By combining equations \eqref{eq: The Complete Secret Message $mathbf{ s }_{ i }$} and \eqref{eq: Aggregated Secret Message $mathbf{ a }_{ j }$}, we observe that the modulo $2$ sum of the $n$ aggregated secret messages $\mathbf{ a }_{ 0 }$, \dots, $\mathbf{ a }_{ n - 1 }$ is the concatenation of the $k$ complete secret messages $\mathbf{ s }_{ 0 }$, \dots, $\mathbf{ s }_{ k - 1 }$. For convenience we call this modulo $2$ sum the \emph{secret ensemble} and denote it by $\mathbf{ S }$:
\begin{align}
	\label{eq: The Secret Ensemble}
	\mathbf{ S }
	\coloneq
	\bigoplus_{ j = 0 }^{ n - 1 }
	\mathbf{ a }_{ j }
	=
	\underbrace { \colorbox {WordAquaLighter40} { $\mathbf { s }_{ k - 1 }$ } }_{ \text{ Block } k - 1 }
	\cdots
	\underbrace { \colorbox {WordAquaLighter60} { $\mathbf { s }_{ 1 }$ } }_{ \text{ Block } 1 }
	\
	\underbrace { \colorbox {WordAquaLighter80} { $\mathbf { s }_{ 0 }$ } }_{ \text{ Block } 0 }
	\ .
\end{align}
An additional advantage of the $\text{DQASIT}_{ n, k }$ algorithm is that every Sender transmits her secret message in a fully anonymous and untraceable manner, which is made possible by entanglement. This hierarchical organization, illustrated in Figure \ref{fig: Information Organization}, is also what makes the algorithm scalable and robust. As mentioned in Definition \ref{def: Information Organization}, all partial secret messages $\mathbf{ s }_{ i \leftarrow j }$ have the same length $m$. The partial secret messages $\mathbf{ s }_{ i \leftarrow 0 }$, \dots, $\mathbf{ s }_{ i \leftarrow n - 1 }$ are the shares from which the complete secret message for $\text{Charlie}_{ i }$ is formed. More precisely, block $i$ of every aggregated secret message  $\mathbf{ a }_{ j }$ is addressed to Charlie$_{ i }$, who recovers $\mathbf { s }_{ i }$ by adding these blocks modulo 2, as in equation \eqref{eq: The Complete Secret Message $mathbf{ s }_{ i }$}.

This organization of the information is mirrored into the layout of the quantum registers utilized by the $n + k$ players. Each player possesses a quantum input register, designated by $\text{AIR}_{ j }$, $0 \leq j \leq n - 1$, for the $n$ Senders, and by $\text{CIR}_{ i }$, $0 \leq i \leq k - 1$, for the $k$ Receivers. Each quantum input register is assumed to be logically partitioned into $k$ blocks, each block containing $m$ qubits, for a total of $k m$ qubits. In particular, Figure \ref{fig: Information Organization} depicts the correspondence between the classical bits of the aggregated secret message $\mathbf{ a }_{ j }$, the qubits of $\text{Alice}_{ j }$'s quantum input register $\text{AIR}_{ j }$, and the qubits of $\text{Charlie}_{ i }$'s quantum input register $\text{CIR}_{ i }$. The idea is that each $\mathbf{ a }_{ j }$ is embedded into the relative phase of the compound system of the $n + k$ mutually entangled quantum registers.

\section{The classical communication scheme}
\label{sec: The Classical Communication Scheme}

The $\text{DQASIT}_{ n, k }$ algorithm requires every Sender to communicate with every Receiver, and every Receiver with every \emph{other} Receiver. This communication is entirely classical and takes place over pairwise authenticated classical channels. We emphasize that:

\begin{itemize}
	\item	[\textcolor{WordAquaAccent2Darker25} \faNetworkWired]
	it takes place only after the players have measured their quantum input registers in the computational basis, and
	\item	[\textcolor{WordAquaAccent2Darker25} \faNetworkWired]
	it concerns the contents of those measured registers.
\end{itemize}

The classical communication scheme is formalized in Definition \ref{def: The Classical Communication Scheme}.

\begin{definition}
	[The Classical Communication Scheme]
	\label{def: The Classical Communication Scheme}
	The scheme defined below realizes the classical communication part of the $\text{DQASIT}_{ n, k }$ algorithm: after the final measurement, the players exchange the contents of the blocks of their measured quantum input registers over pairwise authenticated classical channels. Throughout, $S_{ j }$, $0 \leq j \leq n - 1$, stands for $\text{Alice}_{ j }$, and $R_{ i }$, $0 \leq i \leq k - 1$, stands for $\text{Charlie}_{ i }$; the arrow in $\text{COM}_{ X \leftarrow Y }$ points from the sender to the recipient, in keeping with the ``$i \leftarrow j$'' convention of Definition \ref{def: Information Organization}.
	\begin{itemize}
		\item	
		$\text{COM}_{ R_{ i } \leftarrow S_{ j } }$ designates the transmission from $\text{Alice}_{ j }$ to $\text{Charlie}_{ i }$: Alice$_{ j }$ sends Charlie$_{ i }$ the contents of block $i$ of her quantum input register $\text{AIR}_{ j }$ after the final measurement. All transmissions of this type take place simultaneously, with every Sender addressing every Receiver.
		\item	
		$\text{COM}_{ R_{ i } \leftarrow R_{ t } }$ designates the transmission from $\text{Charlie}_{ t }$ to $\text{Charlie}_{ i }$, where $i \neq t$: Charlie$_{ t }$ sends Charlie$_{ i }$ the contents of block $i$ of his quantum input register $\text{CIR}_{ t }$ after the final measurement. Again, all transmissions of this type take place simultaneously, with every Receiver addressing every \emph{other} Receiver.
	\end{itemize}
\end{definition}

Hence, once the purely quantum part of the algorithm has been completed and the final measurement has taken place, the information that each $\text{Charlie}_{ i }$ needs in order to recover the complete secret message $\mathbf{ s }_{ i }$ intended for him is exchanged in a fully distributed and parallel manner, according to the communication scheme of Definition \ref{def: The Classical Communication Scheme}.

\section{Formal analysis of the $\text{DQASIT}_{ n, k }$ algorithm}
\label{sec: Formal Analysis Of The $text{DQASIT}_{ n, k }$ Algorithm}

This Section presents the formal analysis of the $\text{DQASIT}_{ n, k }$ algorithm and demonstrates its correctness. In implementation terms, the algorithm is realized by the quantum circuit $\text{DQASIT-QC}$, depicted in Figure \ref{fig: The Quantum Circuit DQASIT-QC}. In this circuit, the $n$ Senders, $\text{Alice}_{ 0 }$, \dots, $\text{Alice}_{ n - 1 }$, employ similar local private quantum circuits that differ only in the unitary transformations $U_{ \mathbf{ a }_{ j } }$, $0 \leq j \leq n - 1$, which are uniquely constructed so as to encode the aggregated secret messages $\mathbf{ a }_{ j }$ into the relative phase of the entangled distributed system.

Recall that, by Definition \ref{def: Information Organization}, all partial secret messages have the same length $m$; this also holds for the complete secret messages $\mathbf{ s }_{ i }$, since each one is the XOR of strings of length $m$. For clarity and compatibility with established quantum computing frameworks, the circuit $\text{DQASIT-QC}$, visualized in Figure \ref{fig: The Quantum Circuit DQASIT-QC}, adheres to the following standardized conventions:

\begin{itemize}
	\item	[\textcolor{WordAquaAccent2Darker25} \faReact]
	Qubits follow the little-endian indexing of the Qiskit convention \cite{Qiskit2025}: the least significant qubit appears at the top of the circuit diagram and the most significant qubit at the bottom.
	\item	[\textcolor{WordAquaAccent2Darker25} \faReact]
	Each $\text{Alice}_{ j }$ possesses the quantum input register $AIR_{ j }$, which consists of $k m$ qubits, exactly enough to encode her aggregated secret message $\mathbf{ a }_{ j }$.
	\item	[\textcolor{WordAquaAccent2Darker25} \faReact]
	Additionally, each $\text{Alice}_{ j }$ employs a single-qubit output register $AOR_{ j }$, initialized to the state $\ket{ - }$.
	\item	[\textcolor{WordAquaAccent2Darker25} \faReact]
	Symmetrically, each $\text{Charlie}_{ i }$ uses a quantum input register $CIR_{ i }$, which also contains $k m$ qubits.
	\item	[\textcolor{WordAquaAccent2Darker25} \faReact]
	The unitary transformation $U_{ \mathbf{ a }_{ j } }$ is specific to each $\text{Alice}_{ j }$: its precise form is determined by her aggregated secret message $\mathbf{ a }_{ j }$ and satisfies equation \eqref{eq: Senders Unitary Transforms}.
	\item	[\textcolor{WordAquaAccent2Darker25} \faReact]
	The operator $H^{ \otimes k m }$ denotes the $k m$-fold Hadamard transform, obtained by applying $k m$ Hadamard gates to an input register; it creates the superposition of basis states on which the algorithm relies.
\end{itemize}

The execution of the $\text{DQASIT}_{ n, k }$ algorithm progresses in phases, which are elaborated in the forthcoming subsections.

\subsection{Information distribution phase}
\label{subsec: Information Distribution Phase}

The first phase is the Information Distribution Phase, in which all Senders embed their aggregated secret messages $\mathbf{ a }_{ j }$ into the relative phase of the compound system. As depicted in Figure \ref{fig: The Quantum Circuit DQASIT-QC}, this embedding proceeds in a completely parallel manner. During this phase, every $\text{Alice}_{ j }$ transmits her aggregated secret message $\mathbf{ a }_{ j }$ anonymously and untraceably, by operating only on her own local quantum circuit, even though this circuit is entangled with those of all the other players. The embedding is achieved by her unitary transformation $U_{ \mathbf{ a }_{ j } }$, which encodes $\mathbf{ a }_{ j }$ into the relative phase of the compound system. The unitary transformations $U_{ \mathbf{ a }_{ j } }$ follow the standard scheme:
\begin{align}
	\label{eq: Unitary Transform Standard Scheme}
	U_{ \mathbf{ a }_{ j } }
	&\colon
	\ket{ y }
	\
	\ket{ \mathbf{ x } }
	\rightarrow
	\ket{ y \oplus \left( \mathbf{ a }_{ j } \bullet \mathbf{ x } \right) }
	\
	\ket{ \mathbf{ x } }
	\ ,
	\ 0 \leq j \leq n - 1 \ ,
\end{align}
where $\oplus$ denotes the bitwise XOR and $\bullet$ the inner product modulo $2$: if $\mathbf{ x } = x_{ k m - 1 } \dots x_{ 0 }$ and $\mathbf{ y } = y_{ k m - 1 } \dots y_{ 0 }$, then $\mathbf{ x } \bullet \mathbf{ y } \coloneq x_{ k m - 1 } y_{ k m - 1 } \oplus \dots \oplus x_{ 0 } y_{ 0 }$. In $\text{DQASIT-QC}$, the output register of each Sender is initialized to $\ket{ - }$, so that $\ket{ y } = \ket{ - }$ and \eqref{eq: Unitary Transform Standard Scheme} becomes a phase shift that depends on the inner product of the aggregated secret message with the input state:
\begin{align}
	\label{eq: Senders Unitary Transforms}
	U_{ \mathbf{ a }_{ j } }
	&\colon
	\ket{ - }
	\
	\ket{ \mathbf{ x } }
	\rightarrow
	( - 1 )^{ \mathbf{ a }_{ j } \bullet \mathbf{ x } }
	\
	\ket{ - }
	\
	\ket{ \mathbf{ x } }
	\ ,
	\ 0 \leq j \leq n - 1
	\ .
\end{align}
It is precisely these phase shifts, induced by the unitary transformations $U_{ \mathbf{ a }_{ j } }$, that embed the secret information into the entangled system, preserving anonymity and enabling the distributed operation of the algorithm. Invoking \eqref{eq: p-Fold Extended General $ket{ GHZ_{ r } }$ State} with $p = k m$, we can write the initial state $\ket{ s_{ 0 } }$ of $\text{DQASIT-QC}$ as:
\begin{align}
	\label{eq: Initial State of DQASIT-QC}
	\ket{ s_{ 0 } }
	=
	2^{ - \frac { k m } { 2 } }
	\sum_{ \mathbf{ x } \in \mathbb{ B }^{ k m } }
	\
	\ket{ - }_{ A_{ n - 1 } }
	\
	\ket{ \mathbf{ x } }_{ A_{ n - 1 } }
	\
	\dots
	\
	\ket{ - }_{ A_{ 0 } }
	\
	\ket{ \mathbf{ x } }_{ A_{ 0 } }
	\
	\ket{ \mathbf{ x } }_{ C_{ k - 1 } }
	\
	\dots
	\
	\ket{ \mathbf{ x } }_{ C_{ 0 } }
	\ .
\end{align}
In \eqref{eq: Initial State of DQASIT-QC}, the subscripts $A_{ 0 }$, \dots, $A_{ n - 1 }$ refer to $\text{Alice}_{ 0 }$, \dots, $\text{Alice}_{ n - 1 }$, and the subscripts $C_{ 0 }$, \dots, $C_{ k - 1 }$ to $\text{Charlie}_{ 0 }$, \dots, $\text{Charlie}_{ k - 1 }$; this makes explicit which player possesses each register.

\begin{MyColoredEnvironment}
	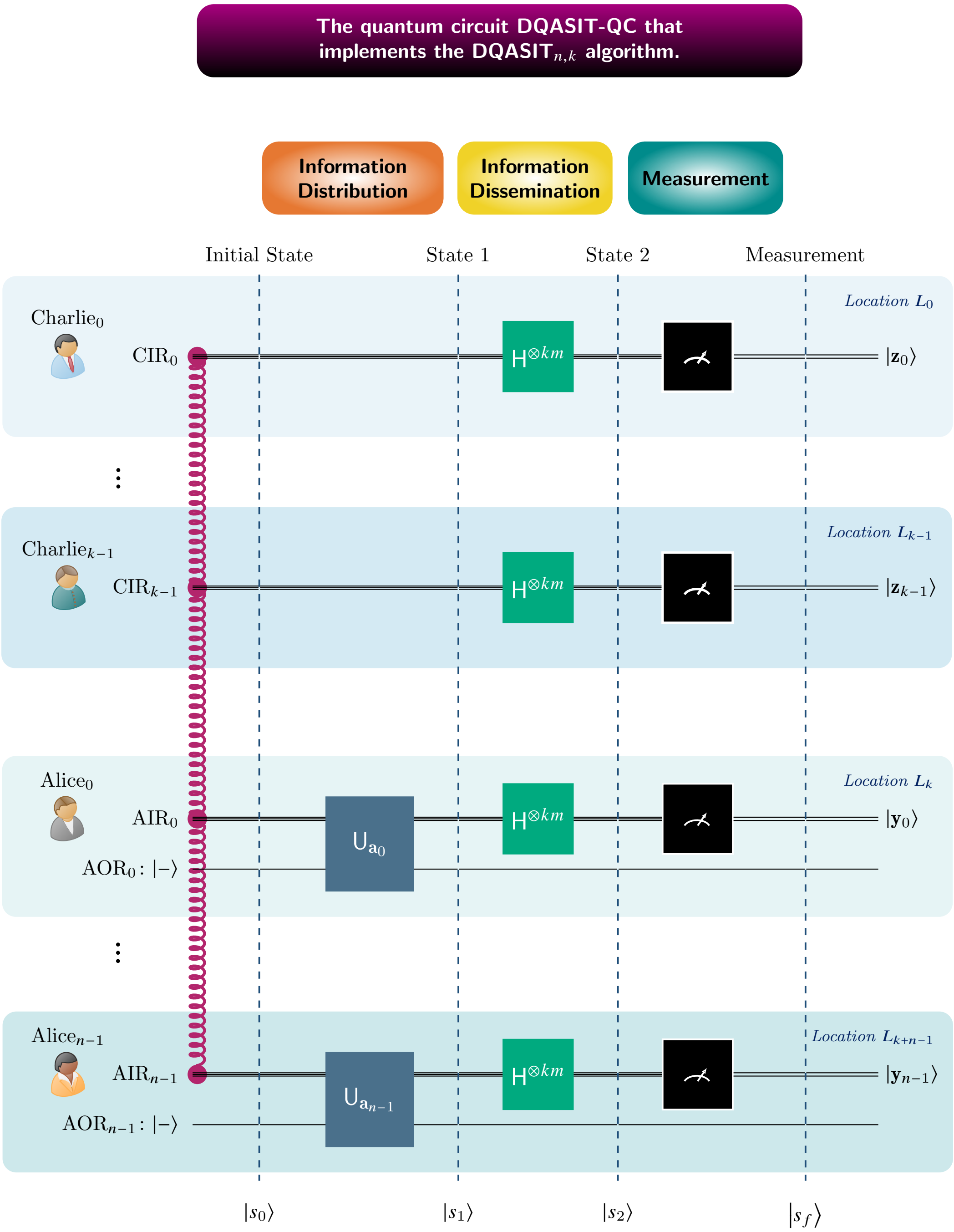
\begin{figure}[H]
		\centering
		\begin{tikzpicture} [ scale = 0.850, transform shape ]
			\begin{yquant}
				nobit AUX_C_0_0;
				nobit AUX_C_0_1;
				[ name = Charlie_0 ] qubits { $\text{CIR}_{ 0 }$ } CIR_0;
				nobit AUX_C_0_2;
				nobit AUX_C_0_3;
				[ name = space_charlie, register/minimum height = 8.000 mm ] nobit space_charlie;
				nobit AUX_C_k_0;
				nobit AUX_C_k_1;
				[ name = Charlie_k_1 ] qubits { $\text{CIR}_{ k - 1 }$ } CIR_k_1;
				nobit AUX_C_k_2;
				nobit AUX_C_k_3;
				[ name = space_top, register/minimum height = 8.000 mm ] nobit space_top;
				nobit AUX_Alice_0_0;
				nobit AUX_Alice_0_1;
				[ name = Alice_0 ] qubits { $\text{AIR}_{ 0 }$ } AIR_0;
				qubit { $\text{AOR}_{ 0 } \colon \ket{ - }$ } AOR_0;
				nobit AUX_Alice_0_2;
				nobit AUX_Alice_0_3;
				[ name = space_0, register/minimum height = 8.000 mm ] nobit space_0;
				nobit AUX_Alice_n-1_0;
				nobit AUX_Alice_n-1_1;
				[ name = Alice_n_1 ] qubits { $\text{AIR}_{ n - 1 }$ } AIR_n_1;
				qubit { $\text{AOR}_{ n - 1 } \colon \ket{ - }$ } AOR_n_1;
				nobit AUX_Alice_n-1_2;
				nobit AUX_Alice_n-1_3;
				[ name = Ph0, WordBlueDarker, line width = 0.250 mm, label = { [ label distance = 0.200 cm ] north: Initial State } ]
				barrier ( - ) ;
				[ draw = SkyBlue4, fill = SkyBlue4, radius = 0.750 cm ] box {\color{white} \large \sf{U}$_{ \mathbf{ a }_{ 0 } }$} (AIR_0 - AOR_0);
				[ draw = SkyBlue4, fill = SkyBlue4, radius = 0.750 cm ] box {\color{white} \large \sf{U}$_{ \mathbf{ a }_{ n - 1 } }$} (AIR_n_1 - AOR_n_1);
				[ name = Ph1, WordBlueDarker, line width = 0.250 mm, label = { [ label distance = 0.200 cm ] north: State 1 } ]
				barrier ( - ) ;
				[ draw = GreenLighter2, fill = GreenLighter2, radius = 0.600 cm ] box {\color{white} \large \sf{H}$^{ \otimes k m }$} CIR_0;
				[ draw = GreenLighter2, fill = GreenLighter2, radius = 0.600 cm ] box {\color{white} \large \sf{H}$^{ \otimes k m }$} CIR_k_1;
				[ draw = GreenLighter2, fill = GreenLighter2, radius = 0.600 cm ] box {\color{white} \large \sf{H}$^{ \otimes k m }$} AIR_0;
				[ draw = GreenLighter2, fill = GreenLighter2, radius = 0.600 cm ] box {\color{white} \large \sf{H}$^{ \otimes k m }$} AIR_n_1;
				[ name = Ph2, WordBlueDarker, line width = 0.250 mm, label = { [ label distance = 0.200 cm ] north: State 2 } ]
				barrier ( - ) ;
				[ line width = .350 mm, draw = white, fill = black, radius = 0.600 cm ] measure CIR_0;
				[ line width = .350 mm, draw = white, fill = black, radius = 0.600 cm ] measure CIR_k_1;
				[ line width = .250 mm, draw = white, fill = black, radius = 0.600 cm ] measure AIR_0;
				[ line width = .250 mm, draw = white, fill = black, radius = 0.600 cm ] measure AIR_n_1;
				[ name = Ph3, WordBlueDarker, line width = 0.250 mm, label = { [ label distance = 0.200 cm ] north: Measurement } ]
				barrier ( - ) ;
				output { $\ket{ \mathbf{ z }_{ 0 } }$ } CIR_0;
				output { $\ket{ \mathbf{ z }_{ k - 1 } }$ } CIR_k_1;
				output { $\ket{ \mathbf{ y }_{ 0 } }$ } AIR_0;
				output { $\ket{ \mathbf{ y }_{ n - 1 } }$ } AIR_n_1;
				\node [ below = 8.000 cm ] at (Ph0) { $\ket{ s_{ 0 } }$ };
				\node [ below = 8.000 cm ] at (Ph1) { $\ket{ s_{ 1 } }$ };
				\node [ below = 8.000 cm ] at (Ph2) { $\ket{ s_{ 2 } }$ };
				\node [ below = 8.000 cm ] at (Ph3) { $\ket{ s_{ f } }$ };
				\node [
					dave,
					scale = 1.500,
					anchor = center,
					left = 0.750 cm of Charlie_0,
					label = { [ label distance = 0.000 cm ] north: $\text{Charlie}_{ 0 }$ }
				]
				() { };
				\node [
					charlie,
					scale = 1.500,
					anchor = center,
					left = 0.400 cm of Charlie_k_1,
					label = { [ label distance = 0.000 cm ] north: $\text{Charlie}_{ k - 1 }$ }
				]
				() { };
				\node [
					bob,
					scale = 1.500,
					anchor = center,
					left = 0.750 cm of Alice_0,
					label = { [ label distance = 0.000 cm ] north: $\text{Alice}_{ 0 }$ }
				]
				() { };
				\node [
					alice,
					scale = 1.500,
					anchor = center,
					left = 0.400 cm of Alice_n_1,
					label = { [ label distance = 0.000 cm ] north: $\text{Alice}_{ n - 1 }$ }
				]
				() { };
				\begin{scope} [ on background layer ]
					\node [
						at = (Ph0.north),
						xshift = 1.600 cm,
						yshift = 1.750 cm,
						rectangle,							
						rounded corners = 7.000 pt,			
						minimum width = 2.750 cm,
						minimum height = 1.250 cm,
						thick,								
						inner sep = 5.000 pt,				
						text width = 2.750 cm,				
						align = center,						
						anchor = center,
						font = \bf \sffamily,				
						text = black,						
						shade,
						shade,
						outer color = OrangeDS,
						inner color = white,
					]
					(InformationDistribution) {Information Distribution};
					\node [
						at = (Ph1.north),
						xshift = 1.310 cm,
						yshift = 1.750 cm,
						rectangle,							
						rounded corners = 7.000 pt,			
						minimum width = 2.300 cm,
						minimum height = 1.250 cm,
						thick,								
						inner sep = 5.000 pt,				
						text width = 2.300 cm,				
						align = center,						
						anchor = center,
						font = \bf \sffamily,				
						text = black,						
						shade,
						shade,
						outer color = YellowDS,
						inner color = white,
					]
					(InformationDissemination) {Information Dissemination};
					\node [
						at = (Ph2.north),
						xshift = 1.500 cm,
						yshift = 1.750 cm,
						rectangle,							
						rounded corners = 7.000 pt,			
						minimum width = 2.300 cm,
						minimum height = 1.250 cm,
						thick,								
						inner sep = 5.000 pt,				
						text width = 2.300 cm,				
						align = center,						
						anchor = center,
						font = \bf \sffamily,				
						text = black,						
						shade,
						shade,
						outer color = Cyan4,
						inner color = white,
					]
					(Measurement) {Measurement};
					\path (Charlie_0) -- (Charlie_k_1) coordinate[midway] (midpoint_charlie);
					\node [ left = 0.425 cm of midpoint_charlie ]
					{ \LARGE \vdots };
					\path (Alice_0) -- (Alice_n_1) coordinate[midway] (midpoint_alice);
					\node [ left = 0.425 cm of midpoint_alice ]
					{ \LARGE \vdots };
					\node [
						at = (Charlie_0),
						rectangle,
						fill = WordAquaAccent1Lighter80!50,
						minimum width = 16.250 cm,
						minimum height = 2.750 cm,
						rounded corners = 2.000 mm,
						xshift = 5.425 cm
					]
					(region_charlie_0) { };
					\node [
						anchor = north east,
						at = (region_charlie_0.north east),
						xshift = -2.000 mm,
						yshift = -2.000 mm,
						font = \footnotesize\itshape,
						text = WordBlueDarkest,
					]
					{ \text{Location} $L_{ 0 }$ };
					\node [
						at = (Charlie_k_1),
						rectangle,
						fill = WordAquaAccent1Lighter60!50,
						minimum width = 16.250 cm,
						minimum height = 2.750 cm,
						rounded corners = 2.000 mm,
						xshift = 5.575 cm
					]
					(region_charlie_k) { };
					\node [
						anchor = north east,
						at = (region_charlie_k.north east),
						xshift = -2.000 mm,
						yshift = -2.000 mm,
						font = \footnotesize\itshape,
						text = WordBlueDarkest,
					]
					{ \text{Location} $L_{ k - 1 }$ };
					\node [
						at = (Alice_0),
						yshift = -0.300 cm,
						rectangle,
						fill = WordAquaAccent2Lighter80!75,
						minimum width = 16.250 cm,
						minimum height = 2.750 cm,
						rounded corners = 2.000 mm,
						xshift = 5.425 cm
					]
					(region_alice_0) { };
					\node [
						anchor = north east,
						at = (region_alice_0.north east),
						xshift = -2.000 mm,
						yshift = -2.000 mm,
						font = \footnotesize\itshape,
						text = WordBlueDarkest,
					]
					{ \text{Location} $L_{ k }$ };
					\node [
						at = (Alice_n_1),
						yshift = -0.300 cm,
						rectangle,
						fill = WordAquaAccent2Lighter60!75,
						minimum width = 16.250 cm,
						minimum height = 2.750 cm,
						rounded corners = 2.000 mm,
						xshift = 5.600 cm
					]
					(region_alice_n) { };
					\node [
						anchor = north east,
						at = (region_alice_n.north east),
						xshift = -2.000 mm,
						yshift = -2.000 mm,
						font = \footnotesize\itshape,
						text = WordBlueDarkest,
					]
					{ \text{Location} $L_{ k + n - 1 }$ };
				\end{scope}
			\end{yquant}
			\node [
				above right = 5.250 cm and 5.250 cm of Charlie_0,
				rectangle,							
				rounded corners = 7.000 pt,			
				minimum width = 10.000 cm,
				minimum height = 1.250 cm,
				thick,								
				inner sep = 5.000 pt,				
				text width = 10.000 cm,				
				align = center,						
				anchor = center,
				font = \bf \sffamily,				
				text = white,						
				shade,
				top color = RedPurple,
				bottom color = black,
			]
			(Label)
			{ The quantum circuit $\text{DQASIT-QC}$ that implements the $\text{DQASIT}_{ n, k }$ algorithm. };
			\scoped [ on background layer ]
			\draw [
				purple4, line width = 1.200 pt, decorate, decoration = { coil, aspect = 0.500, segment length = 4.000 pt, amplitude = 3.000 pt }, shorten <= 0.150 cm, shorten >= 0.150 cm
			]
			( $ (Charlie_0.east) + ( 0.800 mm, 0.000 mm ) $ ) node [ circle, fill, minimum size = 1.500 mm ] () {} -- ( $ (Charlie_k_1.east) + ( 0.800 mm, 0.000 mm ) $ ) node [ circle, fill, minimum size = 1.500 mm ] () {} -- ( $ (Alice_0.east) + ( 0.800 mm, 0.000 mm ) $ ) node [ circle, fill, minimum size = 1.500 mm ] () {} -- ( $ (Alice_n_1.east) + ( 0.800 mm, 0.000 mm ) $ ) node [ circle, fill, minimum size = 1.5 mm ] () {};
			\end{tikzpicture}
		\caption{The quantum circuit $\text{DQASIT-QC}$ is an abstract realization of the $\text{DQASIT}_{ n, k }$ algorithm. The state vectors $\ket{ s_{ 0 } }$, $\ket{ s_{ 1 } }$, $\ket{ s_{ 2 } }$, and $\ket{ s_{ f } }$ describe the evolution of the distributed system.}
		\label{fig: The Quantum Circuit DQASIT-QC}
	\end{figure}
\end{MyColoredEnvironment}

The simultaneous information transmission takes place when the Senders act on their private circuits with their unitary transformations $U_{ \mathbf{ a }_{ 0 } }$, \dots, $U_{ \mathbf{ a }_{ n - 1 } }$, respectively. The cumulative effect of these actions brings $\text{DQASIT-QC}$ to the state $\ket{ s_{ 1 } }$:
\begin{align}
	\label{eq: DQASIT-QC State 1}
	\ket{ s_{ 1 } }
	&=
	2^{ - \frac { k m } { 2 } }
	\sum_{ \mathbf{ x } \in \mathbb{ B }^{ k m } }
	\
	\left(
	U_{ \mathbf{ a }_{ n - 1 } }
	\ket{ - }_{ A_{ n - 1 } }
	\
	\ket{ \mathbf{ x } }_{ A_{ n - 1 } }
	\right)
	\dots
	\left(
	U_{ \mathbf{ a }_{ 0 } }
	\ket{ - }_{ A_{ 0 } }
	\
	\ket{ \mathbf{ x } }_{ A_{ 0 } }
	\right)
	\
	\ket{ \mathbf{ x } }_{ C_{ k - 1 } }
	\
	\dots
	\
	\ket{ \mathbf{ x } }_{ C_{ 0 } }
	\nonumber \\
	&\overset { \eqref{eq: Senders Unitary Transforms} } { = }
	2^{ - \frac { k m } { 2 } }
	\sum_{ \mathbf{ x } \in \mathbb{ B }^{ k m } }
	\
	( - 1 )^{ \mathbf{ a }_{ n - 1 } \bullet \mathbf{ x } }
	\
	\ket{ - }_{ A_{ n - 1 } }
	\
	\ket{ \mathbf{ x } }_{ A_{ n - 1 } }
	\dots
	( - 1 )^{ \mathbf{ a }_{ 0 } \bullet \mathbf{ x } }
	\
	\ket{ - }_{ A_{ 0 } }
	\
	\ket{ \mathbf{ x } }_{ A_{ 0 } }
	\
	\ket{ \mathbf{ x } }_{ C_{ k - 1 } }
	\
	\dots
	\
	\ket{ \mathbf{ x } }_{ C_{ 0 } }
	\nonumber \\
	&=
	2^{ - \frac { k m } { 2 } }
	\sum_{ \mathbf{ x } \in \mathbb{ B }^{ k m } }
	\
	( - 1 )^{ ( \mathbf{ a }_{ n - 1 } \oplus \dots \oplus \mathbf{ a }_{ 0 } ) \bullet \mathbf{ x } }
	\
	\ket{ - }_{ A_{ n - 1 } }
	\
	\ket{ \mathbf{ x } }_{ A_{ n - 1 } }
	\
	\dots
	\
	\ket{ - }_{ A_{ 0 } }
	\
	\ket{ \mathbf{ x } }_{ A_{ 0 } }
	\
	\ket{ \mathbf{ x } }_{ C_{ k - 1 } }
	\
	\dots
	\
	\ket{ \mathbf{ x } }_{ C_{ 0 } }
	\nonumber \\
	&\overset { \eqref{eq: The Secret Ensemble} } { = }
	2^{ - \frac { k m } { 2 } }
	\sum_{ \mathbf{ x } \in \mathbb{ B }^{ k m } }
	\
	( - 1 )^{ \mathbf{ S } \bullet \mathbf{ x } }
	\
	\ket{ - }_{ A_{ n - 1 } }
	\
	\ket{ \mathbf{ x } }_{ A_{ n - 1 } }
	\
	\dots
	\
	\ket{ - }_{ A_{ 0 } }
	\
	\ket{ \mathbf{ x } }_{ A_{ 0 } }
	\
	\ket{ \mathbf{ x } }_{ C_{ k - 1 } }
	\
	\dots
	\
	\ket{ \mathbf{ x } }_{ C_{ 0 } }
	\ .
\end{align}

\begin{MyInfoBox}
[The intuition behind the Information Distribution Phase]
	During the Information Distribution Phase, it is the phenomenon of entanglement that makes it possible to drive the composite system to state $\ket{ s_{ 1 } }$. The $n$ Senders simultaneously embed their secret information by applying their private unitary transformations. Collectively, these $n$ operations encode the secret ensemble $\mathbf{ S }$ into the relative phase of the distributed quantum circuit. This phase encoding exploits superposition and entanglement to transmit the secret information anonymously and untraceably.
\end{MyInfoBox}
\subsection{Information dissemination phase}
\label{subsec: Information Dissemination Phase}

It remains to recover the secret ensemble $\mathbf{ S }$ from the distributed system. To this end, all $n + k$ players uniformly apply the $k m$-fold Hadamard transform to their respective input registers, as visualized in Figure \ref{fig: The Quantum Circuit DQASIT-QC}. This coordinated action disentangles the system in a controlled manner and allows the secret ensemble $\mathbf{ S }$ to be reconstructed: the quantum state of the system transitions from $\ket{ s_{ 1 } }$ to $\ket{ s_{ 2 } }$. This transition highlights the power of entanglement in multiparty quantum algorithms for secure information transmission.
\begin{align}
	\label{eq: DQASIT-QC State 2 - I}
	\ket{ s_{ 2 } }
	=
	2^{ - \frac { k m } { 2 } }
	\sum_{ \mathbf{ x } \in \mathbb{ B }^{ k m } }
	\
	( - 1 )^{ \mathbf{ S } \bullet \mathbf{ x } }
	\
	\
	\ket{ - }_{ A_{ n - 1 } }
	\
	&\left(
	H^{ \otimes k m }
	\ket{ \mathbf{ x } }_{ A_{ n - 1 } }
	\right)
	\dots
	\ket{ - }_{ A_{ 0 } }
	\
	\left(
	H^{ \otimes k m }
	\ket{ \mathbf{ x } }_{ A_{ 0 } }
	\right)
	\nonumber
	\\
	&\left(
	H^{ \otimes k m }
	\ket{ \mathbf{ x } }_{ C_{ k - 1 } }
	\right)
	\
	\dots
	\
	\left(
	H^{ \otimes k m }
	\ket{ \mathbf{ x } }_{ C_{ 0 } }
	\right)
	\ .
\end{align}
The application of the $k m$-fold Hadamard transform $H^{ \otimes k m }$ to the basis ket $\ket{ \mathbf{ x } }$, can be expanded as: $H^{ \otimes k m } \ket{ \mathbf{ x } } = 2^{ - \frac { k m } { 2 } } \sum_{ \mathbf{ w } \in \mathbb{ B }^{ k m } } ( - 1 )^{ \mathbf{ w } \bullet \mathbf{ x } } \ket{ \mathbf{ w } }$, see \cite{Mermin2007, Nielsen2010}. Therefore, state $\ket{ s_{ 2 } }$ can be rewritten as:
\begin{align}
	\label{eq: DQASIT-QC State 2 - II}
	\ket{ s_{ 2 } }
	=
	\
	2^{ - \frac { k m ( n + k + 1 ) } { 2 } }
	&\sum_{ \mathbf{ x } \in \mathbb{ B }^{ k m } }
	\sum_{ \mathbf{ y }_{ n - 1 } \in \mathbb{ B }^{ k m } }
	\dots
	\sum_{ \mathbf{ y }_{ 0 } \in \mathbb{ B }^{ k m } }
	\sum_{ \mathbf{ z }_{ k - 1 } \in \mathbb{ B }^{ k m } }
	\dots
	\sum_{ \mathbf{ z }_{ 0 } \in \mathbb{ B }^{ k m } }
	\
	( - 1 )^{ ( \mathbf{ S } \oplus \mathbf{ y }_{ n - 1 } \oplus \dots \oplus \mathbf{ y }_{ 0 } \oplus \mathbf{ z }_{ k - 1 } \oplus \dots \oplus \mathbf{ z }_{ 0 } ) \bullet \mathbf{ x } }
	\nonumber
	\\
	&\ket{ - }_{ A_{ n - 1 } }
	\
	\ket{ \mathbf{ y }_{ n - 1 } }_{ A_{ n - 1 } }
	\dots
	\
	\ket{ - }_{ A_{ 0 } }
	\
	\ket{ \mathbf{ y }_{ 0 } }_{ A_{ 0 } }
	\
	\ket{ \mathbf{ z }_{ k - 1 } }_{ C_{ k - 1 } }
	\dots
	\
	\ket{ \mathbf{ z }_{ 0 } }_{ C_{ 0 } }
	\ .
\end{align}
The above form of the state $\ket{ s_{ 2 } }$ can be simplified considerably by using the following property of the inner product. For any nonzero bit vector $\mathbf{ c } \in \mathbb{ B }^{ k m }$, exactly half of the bit vectors $\mathbf{ x } \in \mathbb{ B }^{ k m }$ satisfy $\mathbf{ c } \bullet \mathbf{ x } = 0$, while the other half satisfy $\mathbf{ c } \bullet \mathbf{ x } = 1$. For the zero bit vector $\mathbf{ 0 }$, by contrast, $\mathbf{ 0 } \bullet \mathbf{ x } = 0$ holds for all $\mathbf{ x } \in \mathbb{ B }^{ k m }$. This leads to the following dichotomy.

\begin{itemize}
	\item	[\textcolor{WordAquaAccent1Darker25} \faArrowRightLong]
	If $\mathbf{ S } \oplus \mathbf{ y }_{ n - 1 } \oplus \dots \oplus \mathbf{ y }_{ 0 } \oplus \mathbf{ z }_{ k - 1 } \oplus \dots \oplus \mathbf{ z }_{ 0 } \neq \mathbf{ 0 }$, i.e., if $\mathbf{ S } \neq \mathbf{ y }_{ n - 1 } \oplus \dots \oplus \mathbf{ y }_{ 0 } \oplus \mathbf{ z }_{ k - 1 } \oplus \dots \oplus \mathbf{ z }_{ 0 }$, the sum in \eqref{eq: DQASIT-QC State 2 - II} becomes zero. Physically, this cancellation is the result of destructive interference among phase factors, a hallmark of quantum mechanics.
	\item	[\textcolor{WordAquaAccent1Darker25} \faArrowRightLong]
	If, on the other hand, $\mathbf{ S } \oplus \mathbf{ y }_{ n - 1 } \oplus \dots \oplus \mathbf{ y }_{ 0 } \oplus \mathbf{ z }_{ k - 1 } \oplus \dots \oplus \mathbf{ z }_{ 0 } = \mathbf{ 0 }$, i.e., if $\mathbf{ S } = \mathbf{ y }_{ n - 1 } \oplus \dots \oplus \mathbf{ y }_{ 0 } \oplus \mathbf{ z }_{ k - 1 } \oplus \dots \oplus \mathbf{ z }_{ 0 }$, the sum in \eqref{eq: DQASIT-QC State 2 - II} becomes $2^{ k m } \ket{ - }_{ A_{ n - 1 } } \ket{ \mathbf{ y } }_{ A_{ n - 1 } } \dots \ket{ - }_{ A_{ 0 } } \ket{ \mathbf{ y } }_{ A_{ 0 } } \ket{ \mathbf{ z } }_{ C_{ k - 1 } } \dots \ket{ \mathbf{ z } }_{ C_{ 0 } }$. In this case, the amplification is the result of constructive interference, and it manifests \emph{only when the XOR of the input registers of the $n + k$ players matches the secret ensemble $\mathbf{ S }$}.
\end{itemize}

This dichotomy makes it possible to write $\ket{ s_{ 2 } }$ in a compact form that contains only the non-zero contributions; this form shows not only how the secret ensemble $\mathbf{ S }$ is embedded into the relative phase, but also how it can be retrieved.
\begin{align}
	\label{eq: DQASIT-QC State 2 - III}
	\ket{ s_{ 2 } }
	=
	2^{ - \frac { k m ( n + k - 1 ) } { 2 } }
	&\sum_{ \mathbf{ y }_{ n - 1 } \in \mathbb{ B }^{ k m } }
	\dots
	\sum_{ \mathbf{ y }_{ 0 } \in \mathbb{ B }^{ k m } }
	\sum_{ \mathbf{ z }_{ k - 1 } \in \mathbb{ B }^{ k m } }
	\dots
	\sum_{ \mathbf{ z }_{ 0 } \in \mathbb{ B }^{ k m } }
	\nonumber
	\\
	&\ket{ - }_{ A_{ n - 1 } }
	\
	\ket{ \mathbf{ y }_{ n - 1 } }_{ A_{ n - 1 } }
	\dots
	\
	\ket{ - }_{ A_{ 0 } }
	\
	\ket{ \mathbf{ y }_{ 0 } }_{ A_{ 0 } }
	\
	\ket{ \mathbf{ z }_{ k - 1 } }_{ C_{ k - 1 } }
	\dots
	\
	\ket{ \mathbf{ z }_{ 0 } }_{ C_{ 0 } }
	\ ,
\end{align}
where
\begin{align}
	\label{eq: DQASIT-QC Hadamard Entanglement Property}
	\mathbf{ y }_{ n - 1 }
	\oplus
	\dots
	\oplus
	\mathbf{ y }_{ 0 }
	\oplus
	\mathbf{ z }_{ k - 1 }
	\oplus
	\dots
	\oplus
	\mathbf{ z }_{ 0 }
	=
	\mathbf{ S }
	\ .
\end{align}
Equations \eqref{eq: DQASIT-QC State 2 - III} and \eqref{eq: DQASIT-QC Hadamard Entanglement Property} are the mathematical formulation of the \textbf{Hadamard Entanglement Property} \cite{Ampatzis2023, Andronikos2023}. This property captures the information-carrying entanglement that arises among the input registers of the $n + k$ players and is established at the outset of the algorithm.

\begin{MyInfoBox}
[The intuition behind the Information Dissemination Phase]
	During the Information Dissemination Phase, the embedding of the secret ensemble $\mathbf{ S }$ into the relative phase of the distributed quantum circuit manifests itself as a constraint on the contents of the $n + k$ input registers. The secret information is now distributed among all $n + k$ players, and not only among the $n$ Senders, in such a way that its origin cannot be traced. From this point onward, the players can recover this information only by working together. This is a clear demonstration of the reliance of $\text{DQASIT}_{ n, k }$ on quantum entanglement to achieve secure and distributed information processing.
\end{MyInfoBox}
\subsection{Measurement}
\label{subsec: Measurement}

The quantum part of the $\text{DQASIT}_{ n, k }$ algorithm ends when all involved parties—the $n$ Senders and the $k$ Receivers—perform measurements on their respective input registers in the computational basis. This measurement causes the compound quantum system to collapse into its final state, denoted $\ket{ s_{ f } }$. The collapse reflects the resolution of the entangled state into classical outcomes, and by bridging the quantum and classical domains it paves the way for the classical computations of the next phase.
\begin{align}
	\label{eq: DQASIT-QC Final Measurement}
	\ket{ s_{ f } }
	&=
	\ket{ - }_{ A_{ n - 1 } }
	\
	\ket{ \mathbf{ y }_{ n - 1 } }_{ A_{ n - 1 } }
	\dots
	\
	\ket{ - }_{ A_{ 0 } }
	\
	\ket{ \mathbf{ y }_{ 0 } }_{ A_{ 0 } }
	\
	\ket{ \mathbf{ z }_{ k - 1 } }_{ C_{ k - 1 } }
	\dots
	\
	\ket{ \mathbf{ z }_{ 0 } }_{ C_{ 0 } }
	\ ,
	\text{ where }
	\\
	\label{eq: DQASIT-QC Final Sum}
	&\phantom{==}
	\mathbf{ y }_{ n - 1 }
	\oplus
	\dots
	\oplus
	\mathbf{ y }_{ 0 }
	\oplus
	\mathbf{ z }_{ k - 1 }
	\oplus
	\dots
	\oplus
	\mathbf{ z }_{ 0 }
	=
	\mathbf{ S }
	\ .
\end{align}
The validity of equation \eqref{eq: DQASIT-QC Final Sum} does not depend on the exact temporal order of these measurements. Entanglement ensures that, upon measurement, the qubits collapse into correlated states, as dictated by the design of the quantum system. In the $\text{DQASIT}_{ n, k }$ algorithm, the entanglement structure is significantly more complex and the resulting constraint more intricate, but the underlying physical principle remains the same as for simpler entangled systems, such as a two-qubit Bell state. Specifically, the outcomes $\mathbf{ y }_{ n - 1 }, \dots, \mathbf{ y }_{ 0 }$ measured by the $n$ Senders and the outcomes $\mathbf{ z }_{ k - 1 }, \dots, \mathbf{ z }_{ 0 }$ measured by the $k$ Receivers adhere to the entanglement constraint \eqref{eq: DQASIT-QC Final Sum}. This constraint guarantees that the secret ensemble $\mathbf{ S }$ is encoded correctly and can be recovered from the collective measurement outcomes, owing to the non-local correlations inherent in entanglement.

We designate by $\mathbf{ y }_{ j, t }$ Block $t$ of $\mathbf{ y }_{ j }$, where $0 \leq j \leq n - 1$ and $0 \leq t \leq k - 1$; analogously, $\mathbf{ z }_{ i, t }$ designates Block $t$ of $\mathbf{ z }_{ i }$. In view of \eqref{eq: The Secret Ensemble}, we can expand \eqref{eq: DQASIT-QC Final Sum} explicitly in terms of the constituent blocks of $\mathbf{ y }_{ j }$ and $\mathbf{ z }_{ i }$:
\begin{align}
	\label{eq: DQASIT-QC Final Sum Complete Block Form}
	&\mathbf{ y }_{ n - 1, k - 1 } \dots \mathbf{ y }_{ n - 1, 0 }
	\oplus
	\dots
	\oplus
	\mathbf{ y }_{ 0, k - 1 } \dots \mathbf{ y }_{ 0, 0 }
	\oplus
	\mathbf{ z }_{ k - 1, k - 1 } \dots \mathbf{ z }_{ k - 1, 0 }
	\oplus
	\dots
	\oplus
	\mathbf{ z }_{ 0, k - 1 } \dots \mathbf{ z }_{ 0, 0 }
	=
	\nonumber
	\\
	&\mathbf { s }_{ k - 1 }
	\cdots
	\mathbf { s }_{ 1 }
	\
	\mathbf { s }_{ 0 }
	\ ,
\end{align}
which implies that:
\begin{align}
	\label{eq: DQASIT-QC Final Sum Individual Block Form}
	\mathbf{ y }_{ n - 1, i }
	\oplus
	\dots
	\oplus
	\mathbf{ y }_{ 0, i }
	\oplus
	\mathbf{ z }_{ k - 1, i }
	\oplus
	\dots
	\oplus
	\mathbf{ z }_{ 0, i }
	=
	\mathbf { s }_{ i }
	\ ,
	\ 0 \leq i \leq k - 1
	\ .
\end{align}
\subsection{Communication exchange via classical channels}
\label{subsec: Communication Exchange Via Classical Channels}

The conclusion of the $\text{DQASIT}_{ n, k }$ algorithm takes place in the classical domain, through the final actions of the $n + k$ players, who employ the classical communication scheme of Definition \ref{def: The Classical Communication Scheme}. The specifics are listed below.

\begin{itemize}
	\item	[\textcolor{WordAquaAccent2Darker25} \faNetworkWired]
	Every $\text{Alice}_{ j }$ transmits to $\text{Charlie}_{ i }$, via $\mathrm{COM}_{ R_{ i } \leftarrow S_{ j } }$, the contents of block $i$ of her measured outcome, that is, the block $\mathbf{ y }_{ j, i }$. As a result, $\text{Charlie}_{ i }$ obtains all $n$ blocks $\mathbf{ y }_{ 0, i }, \dots, \mathbf{ y }_{ n - 1, i }$.
	\item	[\textcolor{WordAquaAccent2Darker25} \faNetworkWired]
	Additionally, via $\mathrm{COM}_{ R_{ i } \leftarrow R_{ t } }$, every $\text{Charlie}_{ i }$ receives from every \emph{other} $\text{Charlie}_{ t }$, where $i \neq t$, the contents of block $i$ of his measured outcome, that is, the block $\mathbf{ z }_{ t, i }$. Moreover, $\text{Charlie}_{ i }$ knows his own block $\mathbf{ z }_{ i, i }$; consequently, he possesses all $k$ blocks $\mathbf{ z }_{ 0, i }, \dots, \mathbf{ z }_{ k - 1, i }$.
\end{itemize}

The end result of this communication exchange is that every $\text{Charlie}_{ i }$ obtains all $n + k$ blocks $\mathbf{ y }_{ 0, i }, \dots, \mathbf{ y }_{ n - 1, i }$ and $\mathbf{ z }_{ 0, i }, \dots, \mathbf{ z }_{ k - 1, i }$. In view of \eqref{eq: DQASIT-QC Final Sum Individual Block Form}, this knowledge enables him to recover his complete secret message $\mathbf{ s }_{ i }$. We note that all these classical transmissions take place simultaneously: every Sender addresses every Receiver, and every Receiver addresses every \emph{other} Receiver.

\section{The $\text{DQASIT}_{ n, k }$ algorithm in action}
\label{sec: The $text{DQASIT}_{ n, k }$ Algorithm In Action}

This section presents a comprehensive example illustrating the practical realization of the $\text{DQASIT}_{ n, k }$ algorithm. The example serves as a proof of concept for the algorithm's validity and its applicability to real-world scenarios, demonstrating its capability to facilitate secure and anonymous information exchange.

Let us consider a scenario involving two Senders, Alice and Bob, and two Receivers, Charlie and Dave. Alice and Bob aim to transmit their confidential data to Charlie and Dave in a single transaction, while preserving their anonymity and leaving no traceable evidence. Due to hardware constraints, we simplify the example by assuming each partial secret vector contains two bits of information. Table \ref{tbl: Example Parameters} summarizes these parameters.

\begin{MyColoredEnvironment}
	\begin{table}[H]
		\caption{This table summarizes the basic parameters used in this example.}
		\label{tbl: Example Parameters}
		\centering
		\begin{tblr} {
			colspec = { Q [ c, m ] Q [ c, m ] Q [ c, m ] },
			rows = { 3.000 ex },
			hline{ 2, 3 } = { 1.000 pt, white },
			vline{ 2, 3 } = { 2 - 3 } { 1.000 pt, white },
			cell{ 1 } { 1 } = { c = 3} { c, m, bg = MagentaDS, fg = white, font = \bfseries },
			cell{ 2 } { 1 } = { bg = MagentaDS!75 },
			cell{ 2 } { 2 } = { bg = MagentaDS!55 },
			cell{ 2 } { 3 } = { bg = MagentaDS!35 },
			cell{ 3 } { 1 - 3 } = { bg = MagentaDS!15 },
		}
		Parameters \\
		$n$ Senders & $k$ Receivers & Length of Secret Message $m$ \\
		2 & 2 & 2 \\
		\end{tblr}
	\end{table}
\end{MyColoredEnvironment}

In our example, the partial secret messages transmitted by Alice to Charlie and Dave are $\mathbf{ s }_{ C \leftarrow A } = 01$ and $\mathbf{ s }_{ D \leftarrow A } = 10$, respectively. Hence, Alice’s aggregated secret message is $\mathbf{ a }_{ A } = 01 \ 10$, where the left block is
intended for Charlie and the right block for Dave. Analogously,  the partial secret messages transmitted by Bob to Charlie and Dave are $\mathbf{ s }_{ C \leftarrow B } = 10$ and $\mathbf{ s }_{ D \leftarrow B } = 11$, respectively, which implies that Bob's aggregated secret message is $\mathbf{ a }_{ B } = 10 \ 11$. These secret messages are contained in Table \ref{tbl: The Senders}.

\begin{MyColoredEnvironment}
	\begin{table}[H]
		\caption{This table contains the secret information transmitted by the Senders.}
		\label{tbl: The Senders}
		\centering
		\begin{tblr} {
			colspec = { Q [ c, m ] Q [ c, m, 3.500 cm ] Q [ c, m, 3.500 cm ] Q [ c, m, 3.500 cm ] },
			rows = { 3.000 ex },
			hline{ 2 - 4 } = { 2 - 4 } { 1.000 pt, white },
			vline{ 3 - 4 } = { 2 - 4 } { 1.000 pt, white },
			cell{ 1 } { 2 } = { c = 3 } { c, m, bg = WordAquaAccent1Darker25, fg = white, font = \bfseries },
			cell{ 2 } { 2 } = { bg = WordAquaAccent1Lighter40 },
			cell{ 2 } { 3 } = { bg = WordAquaAccent1Lighter60 },
			cell{ 2 } { 4 } = { bg = WordAquaAccent1Lighter80 },
			cell{ 3 - 4 } { 1 } = { bg = WordAquaAccent1Darker25, fg = white, font = \bfseries },
			cell{ 3 - 4 } { 2 - 4 } = { bg = WordAquaAccent1Lighter80!15 },
		}
		& The Senders \\
		& Partial Secret Message to Charlie & Partial Secret Message to Dave & Aggregated Secret Message \\
		Alice & $\mathbf{ s }_{ C \leftarrow A } = 01$ & $\mathbf{ s }_{ D \leftarrow A } = 10$ & $\mathbf{ a }_{ A } = 01 \ 10$ \\
		Bob & $\mathbf{ s }_{ C \leftarrow B } = 10$ & $\mathbf{ s }_{ D \leftarrow B } = 11$ & $\mathbf{ a }_{ B } = 10 \ 11$ \\
		\end{tblr}
	\end{table}
\end{MyColoredEnvironment}

The complete secret message intended for Charlie is $\mathbf{ s }_{ C } = \mathbf{ s }_{ C \leftarrow A } \oplus \mathbf{ s }_{ C \leftarrow B } = 11$, and, similarly, the complete secret message for Dave is $\mathbf{ s }_{ D } = \mathbf{ s }_{ D \leftarrow A } \oplus \mathbf{ s }_{ D \leftarrow B } = 01$. These data are contained in Table \ref{tbl: The Receivers}.

\begin{MyColoredEnvironment}
	\begin{table}[H]
		\caption{This table contains the secret information received by the Receivers.}
		\label{tbl: The Receivers}
		\centering
		\begin{tblr} {
			colspec = { Q [ c, m ] Q [ c, m, 3.500 cm ] Q [ c, m, 3.500 cm ] Q [ c, m, 3.500 cm ] },
			rows = { 3.000 ex },
			hline{ 2 - 4 } = { 2 - 4 } { 1.000 pt, white },
			vline{ 3 - 4 } = { 2 - 4 } { 1.000 pt, white },
			cell{ 1 } { 2 } = { c = 3 } { c, m, bg = WordAquaAccent2Darker25, fg = white, font = \bfseries },
			cell{ 2 } { 2 } = { bg = WordAquaAccent2Lighter40 },
			cell{ 2 } { 3 } = { bg = WordAquaAccent2Lighter60 },
			cell{ 2 } { 4 } = { bg = WordAquaAccent2Lighter80 },
			cell{ 3 - 4 } { 1 } = { bg = WordAquaAccent2Darker25, fg = white, font = \bfseries },
			cell{ 3 - 4 } { 2 - 4 } = { bg = WordAquaAccent2Lighter80!15 },
		}
		& The Receivers \\
		& Partial Secret Message from Alice & Partial Secret Message from Bob & Complete Secret Message \\
		Charlie & $\mathbf{ s }_{ C \leftarrow A } = 01$ & $\mathbf{ s }_{ C \leftarrow B } = 10$ & $\mathbf{ s }_{ C } = 11$ \\
		Dave & $\mathbf{ s }_{ D \leftarrow A } = 10$ & $\mathbf{ s }_{ D \leftarrow B } = 11$ & $\mathbf{ s }_{ D } = 01$ \\
		\end{tblr}
	\end{table}
\end{MyColoredEnvironment}

The quantum circuit implementing this example is constructed using Qiskit \cite{Qiskit2025}. At present Qiskit is unable to simulate the fact that Alice, Bob, Charlie, and Dave are spatially separated; hence, this assumption cannot be accurately reflected in the circuit of Figure \ref{fig: $text{DQASIT-QC}$ Example}, and an actual implementation of the $\text{DQASIT}_{ n, k }$ algorithm would yield a distributed quantum circuit, not the local one shown here. With this caveat in mind, we may verify that this simulation is indeed a localized instance of the $\text{DQASIT}_{ n, k }$ blueprint.

\begin{figure}[H]
	\centering
	\includegraphics [ scale = 0.400, angle = 90, trim = {0.000cm 0.000cm 0.000cm 0.000cm}, clip ]
	{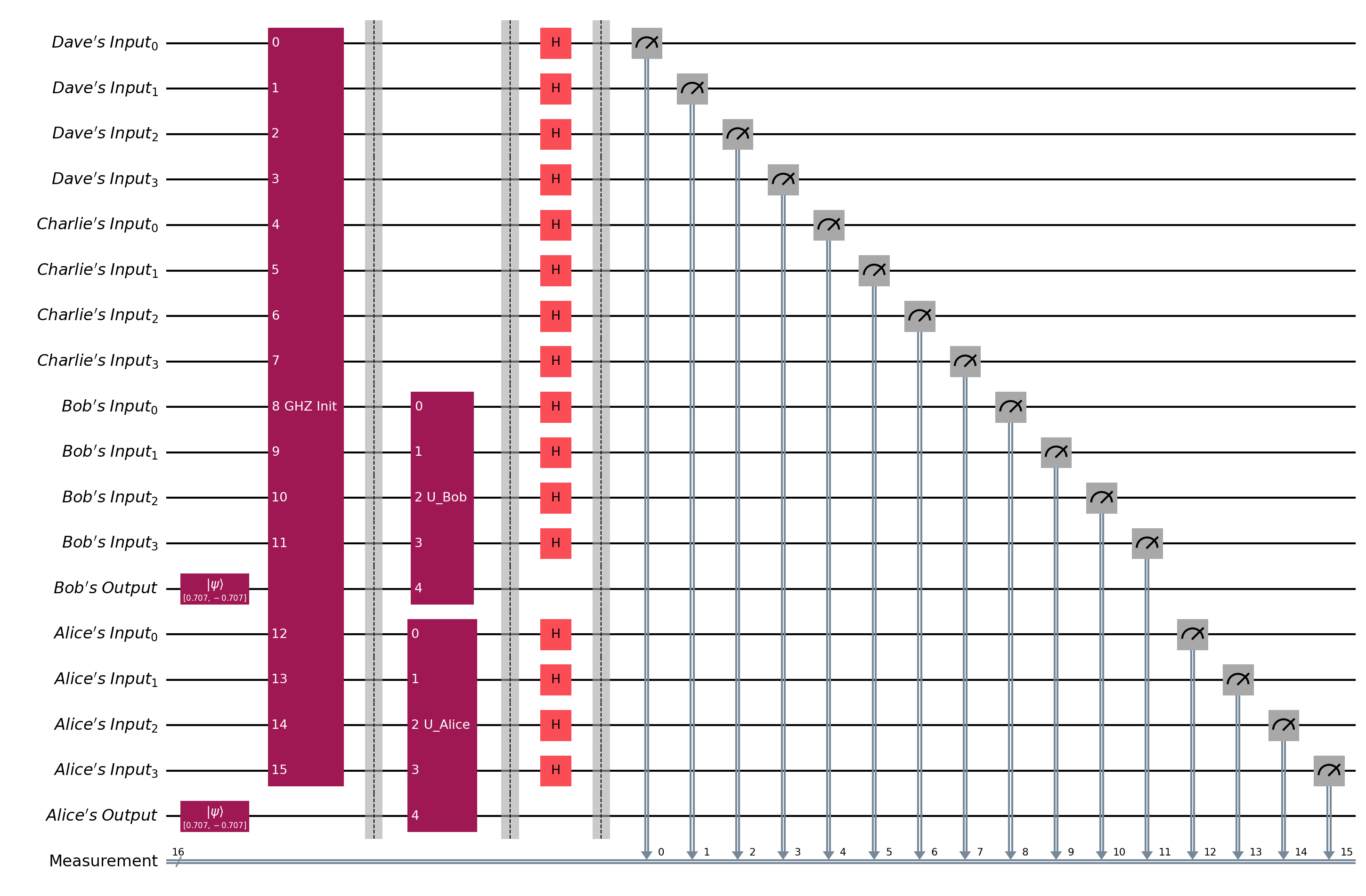}
	\caption{This figure depicts the quantum circuit that realizes this scenario. The circuit was created using Qiskit and is a particular instance of the abstract quantum circuit $\text{DQASIT-QC}$.}
	\label{fig: $text{DQASIT-QC}$ Example}
\end{figure}

The measurements of all four players produce one of the $2^{ 12 } = 4096$ equiprobable outcomes. Plotting all these outcomes would produce an unintelligible figure, so we depict
only a few of them in Figure \ref{fig: $text{DQASIT-QC}$ Histogram}.
The important point is that every observed outcome satisfies the entanglement constraint and therefore equation \eqref{eq: DQASIT-QC Final Sum Individual Block Form}. Consequently, after Alice, Bob, Charlie, and Dave measure their input registers and obtain $\mathbf{ y }_{ A }$, $\mathbf{ y }_{ B }$, $\mathbf{ z }_{ C }$, and $\mathbf{ z }_{ D }$, respectively, the players only need to follow the classical communication scheme of Definition \ref{def: The Classical Communication Scheme} so that Charlie and Dave can recover the complete secret message intended for them.

\begin{figure}[H]
	\centering
	\includegraphics [ scale = 0.875, angle = 90, trim = {0.000cm 0.000cm 0.000cm 0.000cm}, clip ]
	{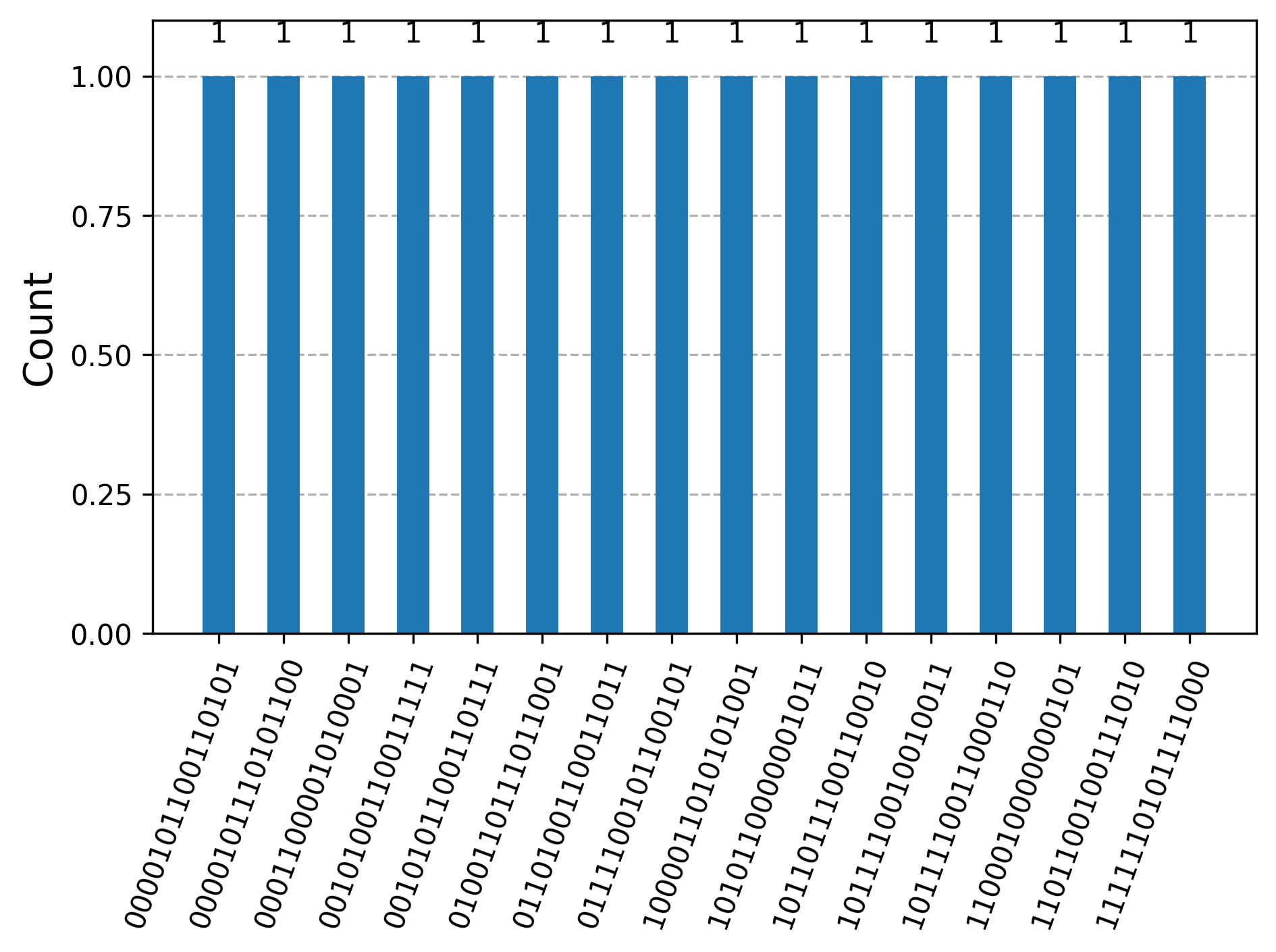}
	\caption{A few of the equiprobable measurement outcomes and their corresponding counts, as produced by the circuit of Figure \ref{fig: $text{DQASIT-QC}$ Example}.}
	\label{fig: $text{DQASIT-QC}$ Histogram}
\end{figure}
\section{Discussion \& conclusions}
\label{sec: Discussion & Conclusions}

This work addresses a scenario involving $n$ information Senders and $k$ information Receivers distributed across diverse geographic locations who engage in information transmission. During this interaction, the Senders aim to transmit arbitrarily large volumes of data in a completely anonymous and untraceable manner. To tackle this challenge, we introduce the Distributed Quantum Algorithm for Simultaneous Information Transmission ($\text{DQASIT}_{ n, k }$), an entanglement-based quantum algorithm that ensures uncompromising privacy and anonymity.

\subsection{Quantitative analysis of the $\text{DQASIT}_{ n, k }$ algorithm}
\label{subsec: Quantitative Analysis Of The $text{DQASIT}_{ n, k }$ Algorithm}

In this subsection we compute the quantum and classical resources required for the operation of the $\text{DQASIT}_{ n, k }$ algorithm. Its operation is governed by the parameters $n$, $k$, and $m$: the number of Senders, the number of Receivers, and the uniform length of each partial secret message, respectively, as depicted in Table \ref{tbl: Example Parameters}. Below, we carefully quantify the quantum resources as functions of $n$, $k$, and $m$.

\begin{itemize}
	\item	[ \textcolor{WordAquaAccent1Darker25} \faReact ]
	Each of the $n$ Senders employs:
		\begin{enumerate}
			[ left = 0.000 cm, labelsep = 0.750 cm, start = 1 ]
			\renewcommand \labelenumi { (\textbf{S}$_{ \theenumi }$) }
			\item
			one quantum input register containing $k m$ qubits,
			\item
			a single-qubit output register,
			\item
			a unitary transformation comprising at most $k m$ CNOT gates, and
			\item
			$k m$ Hadamard gates.
		\end{enumerate}
	\item	[ \textcolor{WordAquaAccent1Darker25} \faReact ]
	Each of the $k$ Receivers employs:
		\begin{enumerate}
			[ left = 0.000 cm, labelsep = 0.750 cm, start = 1 ]
			\renewcommand \labelenumi { (\textbf{R}$_{ \theenumi }$) }
			\item
			one quantum input register containing $k m$ qubits, and
			\item
			$k m$ Hadamard gates.
		\end{enumerate}
\end{itemize}

In total, the required quantum resources are summarized in Table \ref{tbl: Quantum Resources}. It follows that if the Senders and the Receivers are of the same order of magnitude, i.e., $k = \Theta ( n )$, while the length $m$ of each partial secret message is kept fixed, all quantum resources are quadratic in the number of Receivers, i.e., $\Theta ( n^{ 2 } )$. On the other hand, if the number of participants is fixed, then the volume of transmitted information, quantified by $m$, scales linearly, i.e., $\Theta ( m )$.

\begin{MyColoredEnvironment}
	\begin{table}[H]
		\caption{This table shows the quantum resources of the $\text{DQASIT}_{ n, k }$ algorithm.}
		\label{tbl: Quantum Resources}
		\centering
		\begin{tblr} {
			colspec = { Q [ c, m, 3.500 cm ] Q [ c, m, 3.500 cm ] Q [ c, m, 3.500 cm ] },
			rows = { 3.000 ex },
			hline{ 2 - 4 } = { 2 - 4 } { 1.000 pt, white },
			vline{ 3 - 4 } = { 2 - 4 } { 1.000 pt, white },
			cell{ 1 } { 1 } = { c = 3 } { c, m, bg = WordAquaAccent1Darker25, fg = white, font = \bfseries },
			cell{ 2 } { 1 } = { bg = WordAquaAccent1Lighter40 },
			cell{ 2 } { 2 } = { bg = WordAquaAccent1Lighter60 },
			cell{ 2 } { 3 } = { bg = WordAquaAccent1Lighter80 },
			cell{ 3 - 4 } { 1 - 3 } = { bg = WordAquaAccent1Lighter80!15 },
		}
		Quantum Resources \\
		\# Qubits & \# Hadamard Gates & \# CNOT Gates \\
		$n k m + k^{ 2 } m + n$ & $n k m + k^{ 2 } m$ & $n k m$ \\
		\end{tblr}
	\end{table}
\end{MyColoredEnvironment}

In a completely analogous manner, we compute the classical resources for the realization of the classical communication scheme; they are detailed below.

\begin{itemize}
	\item	[ \textcolor{WordAquaAccent2Darker25} \faReact ]
	Every one of the $n$ Senders transmits:
		\begin{enumerate}
			[ left = 0.000 cm, labelsep = 0.750 cm, start = 1 ]
			\renewcommand \labelenumi { (\textbf{S}$_{ \theenumi }$) }
			\item
			$m$ bits to each Receiver.
		\end{enumerate}
	\item	[ \textcolor{WordAquaAccent2Darker25} \faReact ]
	Each of the $k$ Receivers sends:
		\begin{enumerate}
			[ left = 0.000 cm, labelsep = 0.750 cm, start = 1 ]
			\renewcommand \labelenumi { (\textbf{R}$_{ \theenumi }$) }
			\item
			$m$ bits to each \emph{other} Receiver.
		\end{enumerate}
\end{itemize}

These results are summarized in Table \ref{tbl: Classical Resources}. We note again some interesting
special cases: if the Senders and the Receivers are of the same order of magnitude, i.e., $k = \Theta ( n )$, while the length $m$ of each partial secret message is kept fixed, the classical resources are quadratic in the number of Receivers, i.e., $\Theta ( n^{ 2 } )$, whereas if the number of participants is fixed, then the volume of transmitted information, quantified by $m$, scales linearly, i.e., $\Theta ( m )$.

\begin{MyColoredEnvironment}
	\begin{table}[H]
		\caption{This table depicts the classical resources of the $\text{DQASIT}_{ n, k }$ algorithm.}
		\label{tbl: Classical Resources}
		\centering
		\begin{tblr} {
			colspec = { Q [ c, m ] },
			rows = { 3.000 ex },
			hline{ 2 - 4 } = { 2 - 4 } { 1.000 pt, white },
			vline{ 3 - 4 } = { 2 - 4 } { 1.000 pt, white },
			cell{ 1 } { 1 } = { c, m, bg = WordAquaAccent2Darker25, fg = white, font = \bfseries },
			cell{ 2 } { 1 } = { bg = WordAquaAccent2Lighter40 },
			cell{ 3 - 4 } { 1 } = { bg = WordAquaAccent2Lighter80!15 },
		}
		Classical Resources \\
		\# Bits \\
		$n k m + k ( k - 1 ) m = n k m + k^{ 2 } m - k m$ \\
		\end{tblr}
	\end{table}
\end{MyColoredEnvironment}
\subsection{No such thing as a free lunch}
\label{subsec: No Such Thing As A Free Lunch}

In the present NISQ era, the $\text{DQASIT}_{ n, k }$ algorithm inevitably conforms to the principle of ``no such thing as a free lunch.'' The fact that $n + k$ spatially separated participants must operate in full parallel mode, in one go rather than serially, imposes stringent requirements on the quantum resources. The cumulative number of qubits is $n k m + k^{ 2 } m + n$, while the total number of Hadamard gates is $n k m + k^{ 2 } m$ and the number of binary CNOT gates is at most $n k m$. Since physical qubits remain a scarce and costly resource, a central research challenge is to identify encoding strategies and architectural optimizations that minimize qubit overhead while retaining the anonymity and security guarantees of the algorithm.

Although modern experimental platforms allow for the preparation of complex entangled resource states—including W states, cluster states, graph states, and higher-dimensional entanglement—state preparation remains a non-trivial bottleneck. Such states typically require non-constant-depth circuits with entangling operations that accumulate errors as the number of parties increases. In particular, when the number of Senders and Receivers $n + k$ becomes large, both state fidelity and preparation time degrade sharply, exacerbated by limited qubit connectivity and the non-negligible error rates of contemporary devices. Even the most advanced circuit-model architectures, such as IBM’s 1,121-qubit Condor processor \cite{IBMCondor2023} and its successor Heron \cite{IBMHeron2024}, cannot yet prepare large-scale entangled states with fault-tolerant guarantees. While efficient circuit constructions for generating $\ket{ GHZ }$ states exist—requiring only logarithmic depth as shown in \cite{Cruz2019}—in practice such circuits remain bounded by gate fidelities, qubit coherence times, and crosstalk effects. Thus, although there is no theoretical ceiling on the values of $n$ and $m$ in the $\text{DQASIT}_{ n, k }$ algorithm, the physical limits of current hardware impose strict thresholds on the size and fidelity of $\ket{ GHZ_{ n + k } }$ tuples that can be reliably realized.

\subsection{Synopsis}
\label{subsec: Synopsis}

We conclude this article with a concise summary of the principal strengths of the proposed algorithm.

\begin{MyInfoBox}
[Synopsis]
	\begin{itemize}
		\item	[ \textcolor{WordAquaAccent2Darker25} \faPeopleGroup ]
		\textbf{Many-to-Many Simultaneous Information Transmission.}
		In contrast to bilateral protocols that face significant scalability challenges in multi-party settings, our algorithm enables concurrent, unidirectional broadcasts from multiple Senders to multiple Receivers. Consider, for example, a quantum-secured financial consortium in which several banks (Senders) simultaneously transmit encrypted market forecasts to a diverse group of analysts (Receivers) within a single entangled exchange. Each forecast remains individually tailored yet is collectively protected. This multicast capability substantially reduces bandwidth overhead and improves throughput in bandwidth-constrained quantum channels.
		\item	[ \textcolor{WordAquaAccent2Darker25} \faMask ]
		\textbf{Anonymity, Privacy, and Untraceability.}
		Privacy is treated as a foundational requirement and is enforced at every layer of the design. No Receiver obtains any information about another Receiver’s secret, because the entangled encoding isolates individual payloads. Additionally, Receivers are unable to attribute particular data fragments to specific Senders, owing to the nature of the entanglement distribution. This untraceability effectively resists traffic-analysis attacks in which an adversary might otherwise correlate message timing or volume to infer relationships among participants. Potential applications include the protection of whistleblower networks and the support of anonymous voting in quantum-secure democratic systems.
		\item	[ \textcolor{WordAquaAccent2Darker25} \faGlobe ]
		\textbf{Fully Distributed Operation Across Geographically Dispersed Agents.}
		Recognizing the practical constraints of contemporary quantum networks, the algorithm is designed to operate with layers located at arbitrary geographic positions—whether satellite relays or edge nodes within a quantum mesh. This geographic flexibility enables deployment in genuinely distributed environments.
	\end{itemize}
\end{MyInfoBox}
\subsection*{Data Availability}
\label{subsec: Data Availability}

The code for running local instances of the $\text{DQASIT}_{ n, k }$ algorithm, including the example of Section \ref{sec: The $text{DQASIT}_{ n, k }$ Algorithm In Action}, is publicly available at \url{https://github.com/mixstef/DQASITnSkR-QC}.

\bibliographystyle{ieeetr}
\bibliography{DQASITnSkR}

\end{document}